\documentclass[pr,twocolumn,
nofootinbib,byrevtex]{revtex4-2}
\usepackage{amsmath,amsfonts,amssymb,amscd,amsxtra,amsthm}
\usepackage{graphicx}
\usepackage{bm}
\usepackage{epstopdf}

\begin{document}

\title{Polarization-dependent Glauber theory of light-vector-meson
photoproduction and nuclear transparency with Reggeized elementary
amplitudes}

\author{Byung-Geel Yu}%
\email{bgyu@kau.ac.kr}%
\affiliation{Center for Exotic Nuclear Studies, Institute for Basic Science, Daejeon 34126, Korea}
\affiliation{Research Institute of Basic Science, Korea Aerospace University, Goyang 10540, Korea}

\author{Kook-Jin Kong}%
\email{kong@kau.ac.kr}%
\affiliation{Research Institute of Basic Science, Korea Aerospace University, Goyang 10540, Korea}

\author{Tae Keun Choi}%
\email{tkchoi@yonsei.ac.kr}%
\affiliation{Department of Physics and Engineering Physics, Yonsei University, Wonju 26493, Korea}


\begin{abstract}

We formulate a polarization-dependent Glauber theory for coherent
and incoherent photoproduction of $\rho^0$, $\omega$, and $\phi$
mesons from nuclei, in which the elementary $\gamma N\to VN$ and
forward $VN\to VN$ amplitudes are obtained from the same Reggeized
meson-exchange and Pomeron model. The production amplitude is
evaluated at the physical momentum transfer, while the total cross
section and the real-to-imaginary ratio of each vector-meson
polarization follow from the forward amplitude through the optical
theorem. Without adjusting couplings to nuclear data, the
calculation reproduces the measured mass-number,
momentum-transfer, and energy dependences of coherent and
incoherent production; ordinary meson exchanges matter near
threshold, Pomeron exchange dominates at higher energies, and
forward production is almost entirely transverse. An additional
energy-independent $\rho^0$ mass reduction of the Brown--Rho type,
implemented as a real eikonal phase, steepens the mass-number
dependence of the coherent cross section and degrades its
agreement with the data, whereas finite-coherence shadowing
improves the high-energy coherent $\rho^0$ cross section. The
Regge-predicted attenuation describes the CBELSA/TAPS $\omega$
transparencies, and the predicted $\sigma_{\phi N}\simeq13.5$ mb
at $p_\phi\simeq1$ GeV/$c$ lies near the lower end of the $\phi N$
absorption measured in proton--nucleus collisions. The
SPring-8/LEPS $\phi$ data instead favor an effective $\sigma_{\phi
N}$ of about 40--50 mb, and the CLAS $\omega$ ratios favor an
absorption far above the hadronic scale, in about $2\sigma$
tension with CBELSA/TAPS. A phenomenological two-channel
$\omega$--$\phi$ propagation in the quark-flavor basis accounts
for neither discrepancy; for the $\phi$, OZI-evading $K\bar K$
intermediate states are a more natural source of extra absorption
but account for only part of it.

\end{abstract}

\maketitle

\section{Introduction}

Photoproduction of vector mesons from nuclei probes both the
production mechanism on a bound nucleon and the subsequent propagation
of the meson through nuclear matter.  The subject is relevant to the
12-GeV program at Jefferson Lab and to the future Electron-Ion
Collider \cite{acca,lomn,ali}.  The light vector mesons
$V=\rho^0,\omega,\phi$ provide complementary tests because their
masses, flavor structure, electromagnetic couplings, and decay widths
are different. At sufficiently high energies and small momentum
transfer, their photoproduction develops a diffractive component
commonly associated with Pomeron exchange, while ordinary meson
exchanges remain relevant near threshold. Nuclear
measurements have accordingly provided probes of meson absorption,
photon shadowing, collision broadening, and possible in-medium changes
of vector-meson properties
\cite{kolbig,margolis,bauer,yennie,peters,post,wood1,
kotulla-elsa,nanova-elsa,ishikawa,wood,leupold}.

Conventional Glauber treatments usually combine vector-meson
dominance (VMD) with the optical theorem.  The elementary
photoproduction factor is then expressed through a
polarization-averaged total cross section $\sigma_{VN}$ and the
ratio $\alpha_{VN}$ of the real to imaginary part of the forward
$VN$ amplitude \cite{sibi2002,sibi2006,chudakov}.  Because direct
scattering data are unavailable for unstable vector mesons, these
quantities are inferred from photonuclear reactions or supplied
phenomenologically. For reference, the conventional
polarization-averaged Glauber--VMD relations and their factorized
nuclear form are collected in Appendix~\ref{app:conventional}.
This procedure is useful in the forward limit, but it does not
explicitly retain the polarization and exchange structure of the
elementary $\gamma N\to VN$ reaction in the nuclear amplitude. In
conventional treatments, the hadronic input is commonly specified
only through an $s$-dependent forward amplitude, without
explicitly implementing a vacuum hadronic model, such as a Regge
description, in the nucleon calculation \cite{omega2019,phi2017}.
Moreover, in the commonly used forward-factorized Glauber--VMD
prescription, the elementary production input is specified through
its forward limit, although a finite momentum is transferred to the
nucleus in the physical reaction. A more differential description
therefore evaluates the production amplitude at the actual momentum
transfer while retaining the forward $VN$ amplitude appropriate for
eikonal attenuation.

Polarization-resolved attenuation has been considered before, notably
in Ref.~\cite{chudakov}, where transverse and longitudinal cross
sections were inferred from coherent and incoherent photoproduction
data. The new element of the present work is that the production
amplitude, including its finite-$t$ exchange and helicity structure,
and the forward $VN$ amplitude that fixes $\alpha_{VN}^{\lambda}$ and
$\sigma_{VN}^{\lambda}$ are derived from the same Reggeized model with
couplings fixed by free-space reactions. Apart from explicitly
identified effective inputs, namely the shadowing strength
$\sigma_{\rho N,{\rm sh}}$ of the high-energy coherent $\rho^0$
calculation, the strength $C_\rho$ of the $\rho^0$ mass-shift test, and
the effective $\sigma_{\phi N}$ determined in Sec.~\ref{sec:transparency},
no attenuation parameter is fitted to nuclear data.

Here we use a common Regge-based construction for the production
amplitude and the forward $VN$ interaction, with the corresponding
hadronic couplings related through VMD where required. The elementary
$\gamma N\to VN$ amplitude is evaluated at the physical momentum
transfer $t$, whereas the subsequent $VN$ rescattering is treated
in the forward direction along the produced-meson trajectory.
These elementary amplitudes contain Reggeized scalar,
pseudoscalar, tensor, and axial-vector meson exchanges together
with the Pomeron, with interaction vertices fixed from effective
Lagrangians and free-space reactions
\cite{omega2019,phi2017,baron-regge,guidal,btk2011,titov1999}. The
polarization-dependent elementary production amplitude
$f_{\gamma N}^{\lambda}(s,t)$, including its finite-$t$ exchange
structure, is evaluated at the external momentum transfer. The
attenuation parameters $\alpha_{VN}^{\lambda}$ and
$\sigma_{VN}^{\lambda}$ are obtained from the corresponding
forward $VN\to VN$ amplitude, with the latter determined by the
optical theorem.  The transverse and longitudinal components and
the Pomeron- and meson-exchange contributions can therefore be
traced from the nucleon reaction to the nuclear observable.

Because the nuclear propagation is implemented along the photon
axis, the finite-$t$ calculation is restricted to the largest acute
laboratory production angle for which the beam-axis and tilted
straight paths agree within a prescribed accuracy. This retains the
finite-$t$ dependence of the Reggeized production amplitude while
restricting the nuclear propagation to the angular domain in which
the beam-axis eikonal geometry is accurate.

A further advantage of the amplitude-level construction is that
possible in-medium changes can be introduced in the propagation
without altering the vacuum elementary production mechanism. For
the $\rho^0$, Brown--Rho scaling and QCD sum-rule studies motivate
an examination of a density-dependent mass reduction in connection
with partial restoration of chiral symmetry, while hadronic
many-body calculations indicate substantial broadening and
redistribution of spectral strength
\cite{brownrho,hatsudalee,peters,post,leupold}. We therefore test
a local-density $\rho^0$ mass shift as a real coherent propagation
phase, keeping the coupling constants and the absorptive $\rho N$
interaction at their vacuum values. This is a phenomenological phase
test rather than a self-consistent calculation of the in-medium
$\rho^0$ spectral function, since the production vertices,
absorptive interaction, and collision width are not modified with
density. The use of a local in-medium dispersion relation for a fast
propagating $\rho^0$ is a WKB modeling assumption; possible formation
and finite-lifetime effects are not resolved in this phase test.
A corresponding downward shift is not established
unambiguously for the $\omega$, and the
expected $\phi$ mass shift at normal nuclear density is smaller;
vacuum masses are consequently retained for those two channels
\cite{nanova-elsa,kotulla-elsa,klinglphi,leupold}.

The same Regge-based elementary inputs are also applied to forward
differential nuclear transparencies. Experimental $\omega$ and
$\phi$ results from
CBELSA/TAPS, SPring-8/LEPS, and JLab/CLAS are considered, together with
a $\rho^0$ prediction for comparison
\cite{kotulla-elsa,ishikawa,wood}. Final-state attenuation
is calculated from the forward Reggeized $VN$ amplitude;
finite-coherence photon shadowing and a two-channel $\omega$--$\phi$
optical propagator are introduced as separate nuclear approximations,
and the effective $\phi N$ absorption implied by the LEPS data is
determined within the same Glauber calculation and compared with
proton-induced measurements.
The transparency calculation follows the production and propagation
of the parent meson and does not include experiment-specific
photon-flux and acceptance averaging or final-state interactions of
its decay products. Within these limitations, the formulation
provides a common basis for comparing the elementary production
mechanism, the forward $VN$ interaction, and the measured attenuation.

Section~II develops the polarization-dependent Glauber formalism and
the Reggeized elementary amplitudes. Section~III analyzes the coherent
and incoherent nuclear cross sections for the three vector mesons,
including the local-density $\rho^0$ mass-shift test. Section~IV
presents the forward nuclear transparencies, finite-coherence
shadowing, the effective $\phi N$ absorption, the
phenomenological two-channel $\omega$--$\phi$ propagation model, and
the common pattern of the transparency comparisons.
Section~V summarizes the
results. Appendices~A--D give the conventional polarization-averaged
Glauber--VMD formulation, the numerical definition of the beam-axis
eikonal domain, the derivation of the local-density $\rho^0$
mass-shift phase, and the two-channel $\omega$--$\phi$ optical
propagation, respectively.

\section{Polarization-dependent Glauber formulation with Reggeized
 elementary amplitudes}
\label{sec:glauber}

The nuclear amplitude combines two distinct elementary inputs.  The
polarization-dependent production amplitude
$f_{\gamma N}^{\lambda}(s,t)$ is evaluated at the external momentum
transfer, whereas final-state attenuation is determined from the
diagonal forward amplitude $f_{VN}^{\lambda}(s,0)$ for the same
vector-meson polarization.  This separation avoids the
forward-factorization of the elementary photoproduction process employed
in a scalar Glauber--VMD prescription and permits the recoil,
exchange, and helicity dependences to be treated over the forward
angular domain specified below.

\subsection{Reaction kinematics and frame conventions}
\label{subsec:kinematics}

We consider
\begin{eqnarray}
\gamma+A &\longrightarrow& V+X, \label{reaction}
\end{eqnarray}
where $X=A$ denotes coherent production with the nucleus in its
ground state, whereas $X=A'$ denotes excitation or breakup of the
residual system in the incoherent channel.

The Glauber treatment applies when the incident momentum is
sufficiently large that the bound nucleons may be treated as
approximately stationary during the reaction and the produced
meson propagates along a nearly straight trajectory through the
nucleus~\cite{glauber,charles}. We take the photon direction as
the $z$ axis of the nuclear laboratory frame perpendicular to the
impact parameter ${\bm b}$. The four-momenta of the incident
photon, the vector meson produced in the primary reaction, and the
vector meson after a subsequent elastic collision are denoted by
$k^\mu$, $q^\mu$, and $q_V^\mu$, respectively. Throughout this
work, unstarred momenta refer to the nuclear laboratory frame,
whereas an asterisk denotes the c.m. frame of the elementary
subprocess in which the momentum occurs. In particular, $q^\mu$ is
both the produced-meson momentum in the primary photoproduction
process and the incident-meson momentum in the subsequent elastic
$VN$ collision.

The two elementary subprocesses are
\begin{eqnarray}
\gamma(k)+N(p) &\longrightarrow& V(q)+N(p'),
\label{gammaN-process}
\\
V(q)+N(p) &\longrightarrow& V(q_V)+N(p'). \label{VN-process}
\end{eqnarray}
Their invariant amplitudes are evaluated in the corresponding
nucleon center-of-mass systems.  Since the amplitudes are
expressed in terms of the Lorentz invariants $s$ and $t$, the same
four-momentum symbols may be carried over without a separate
frame-dependent redefinition.  Whenever momentum magnitudes in a
subprocess c.m. frame are required explicitly, an asterisk is
attached.  Thus, $k^*$ and $q^*$ denote the photon and
vector-meson momentum magnitudes in the $\gamma N$ c.m. system,
whereas $q^*$ and $q_V^*$ denote the incident and final
vector-meson momentum magnitudes in the $VN$ c.m. system.  For
elastic $VN$ scattering, $q_V^*=q^*$.

The production angle entering the nuclear geometry is defined in
the nuclear laboratory frame by $\theta_{\gamma N}^{\rm lab} =
\angle(\boldsymbol{k},\boldsymbol{q})$. The elastic $VN$
scattering angle is defined in the $VN$ c.m. system by
$\theta_{VN}^{*} =
\angle(\boldsymbol{q}^{*},\boldsymbol{q}_{V}^{*})$. Only forward
intranuclear rescattering is included, $\theta_{VN}^{*}=0,\
\boldsymbol{q}_{V}^{*}\parallel\boldsymbol{q}^{*}$, and
$q_V^{*}=q^{*}$. Correspondingly, the elastic rescattering does
not change the meson propagation direction in the nuclear
laboratory frame, $\boldsymbol{q}_{V}\parallel\boldsymbol{q}$. A
vector meson produced at a finite $\theta_{\gamma N}^{\rm lab}$
therefore continues along the same direction through the nucleus
in the forward rescattering approximation.

We define the four-momentum transferred to the target by
\begin{eqnarray}
\Delta^\mu=k^\mu-q^\mu, \qquad t=\Delta^2.
\label{momentum-transfer}
\end{eqnarray}
In the nuclear laboratory frame, within the static-nucleus
approximation,
\begin{eqnarray}
-t &\simeq& \Delta_t^2+\Delta_l^2, \label{static-t}
\\
\boldsymbol{\Delta}_t&=&-\boldsymbol{q}_t, \qquad
\Delta_l=|\boldsymbol{k}|-q_z,
\label{momentum-transfer-components}
\end{eqnarray}
so that $\Delta_l>0$ and $\Delta_l\simeq m_V^2/(2k^0)$ in the
forward high-energy limit. The forward value $t=t_0$ corresponds to
$\theta_{\gamma N}^{\rm lab}=0$.  Explicitly,
\begin{eqnarray}
t &=&m_V^2-2k^0q^0
 +2|\boldsymbol{k}|\,|\boldsymbol{q}|
 \cos\theta_{\gamma N}^{\rm lab}.
\label{t-production-angle}
\end{eqnarray}
The same invariant $t$ enters the elementary $\gamma N\to
VN$ amplitude evaluated in its c.m. frame. Equation~(\ref{static-t})
is a static-limit relation rather than an exact laboratory identity:
for the physical four-momentum transfer,
$-t=\Delta_t^2+\Delta_l^2-(q^0-k^0)^2$.
The numerical nuclear phase uses the positive longitudinal transfer
$Q_l=\sqrt{\max[0,-t-\Delta_t^2]}$, which reproduces the invariant $t$
exactly, whereas the elementary
production kinematics are calculated at the invariant $t$.
Section~III.A gives the sensitivity of the coherent $\rho^0$ cross
section to this choice of longitudinal transfer.

\subsection{Coherent vector-meson production}
\label{subsec:coherent}

The factor $1/4$ averages over the two incident photon polarizations
and the two initial nucleon-spin states. The recoil-nucleon spin is
summed, as is the vector-meson polarization for the unpolarized
cross section. A fixed-$\lambda$ result is obtained by omitting the
sum over that final polarization.
\begin{eqnarray}
\frac{d\sigma_{\gamma A}^{\rm coh}}{dt} =
\frac{1}{4} \sum_{\lambda_\gamma,s_N} \sum_{\lambda,s_N'} \left|
 f_{\gamma N}^{\lambda,
 s_N';\lambda_\gamma,s_N}(s,t)
\,{ \cal I}_{A}^{\lambda}(s,t) \right|^2, \label{coherent}
\end{eqnarray}
where
\begin{eqnarray}
{\cal I}_{A}^{\lambda}(s,t) &=& \int d^2b
\int_{-\infty}^{\infty}dz\, \varrho_A(b,z) \exp\left[
 i\left(
 \boldsymbol{\Delta}_t\cdot\boldsymbol{b}
 +\Delta_l z
 \right)
\right]
\nonumber\\
&&\times \exp\left[ -\frac{1}{2}
\left(1-i\alpha_{VN}^{\lambda}\right) \sigma_{VN}^{\lambda}
T_z(b,z) \right], \label{coherent-integral}
\end{eqnarray}
and the nuclear thickness with the nuclear density of mass number
$A$ is
\begin{eqnarray}
T_z(b,z)&=&\int_z^\infty dz'\,\varrho_A(b,z').
\end{eqnarray}
For compact notation we use
\begin{eqnarray}
f_{\gamma N}^{\lambda}(s,t) &\equiv& f_{\gamma N}^{\lambda,s_N';
\lambda_\gamma,s_N}(s,t), \label{abbreviated-production-amplitude}
\end{eqnarray}
with the corresponding spin sums understood. The transverse and
longitudinal coherent cross sections are obtained from
$\lambda=\pm1$ and $\lambda=0$, respectively.

The attenuation parameters are determined from the forward
diagonal $VN$ amplitude. Helicity-changing amplitudes are
neglected in the diffractive region, and both the vector-meson
helicity and the nucleon spin are taken to be conserved,
\begin{eqnarray}
f_{VN}^{\lambda}(s,0) &\equiv& f_{VN}^{\lambda,s_N;
\lambda,s_N}(s,t_{VN}=0). \label{diagonal-vn-amplitude}
\end{eqnarray}
The two nucleon-spin projections give the same diagonal amplitude
in the present model, and the nucleon-spin label is suppressed
below. The ratio of the real to imaginary parts is
\begin{eqnarray}
\alpha_{VN}^{\lambda}(s) &=& \frac{{\rm
Re}\,f_{VN}^{\lambda}(s,0)}
     {{\rm Im}\,f_{VN}^{\lambda}(s,0)}.
\label{alpha}
\end{eqnarray}

With the standard phase convention, the optical theorem gives
\begin{eqnarray}
\sigma_{VN}^{\lambda}(s) &=&(\hbar c)\frac{4\pi}{q^{*}} {\rm
Im}\,f_{VN}^{\lambda}(s,0), \label{optical-theorem}
\end{eqnarray}
where $q^{*}$ is the incident vector-meson momentum magnitude in the
$VN$ c.m. system; for elastic scattering, $q_V^{*}=q^{*}$. We have verified that the
Reggeized forward amplitudes satisfy
${\rm Im}\,f_{VN}^{\lambda}(s,0)>0$ for every channel and polarization
over the kinematic range considered.
Although Eq.~(\ref{optical-theorem}) uses the forward elastic
amplitude, its imaginary part determines the total cross section,
\begin{eqnarray}
\sigma_{VN}^{\lambda} &=& \sigma_{VN,{\rm el}}^{\lambda} +
\sigma_{VN,{\rm inel}}^{\lambda}. \label{total-decomposition}
\end{eqnarray}
It is therefore this total cross section, rather than the
integrated elastic cross section, that enters the eikonal
attenuation factor. Since the Reggeized forward amplitude is an
effective hadronic representation rather than a fully unitary
coupled-channel solution, $\sigma_{VN}^{\lambda}$ should be
understood as the polarization-dependent total cross section
predicted within the present Regge model.

The external momentum transfer must be treated consistently in the
elementary production factor and in the nuclear recoil integral.
The full calculation adopted here has the schematic form
\begin{eqnarray}
\frac{d\sigma_{\gamma A}^{\rm coh}}{dt}(s,t) &=&
\frac{d\sigma_{\gamma N}}{dt}(s,t) \left|{\cal
I}_{A}(s,t)\right|^2, \label{full-t-model}
\end{eqnarray}
for the dependence of the nuclear cross section on energy, angle,
and mass-number.
For comparison, a forward-factorized approximation would fix only
the elementary production factor at $t=t_0$,
\begin{eqnarray}
\frac{d\sigma_{\gamma A}^{\rm coh}}{dt}(s,t) &=& \left.
\frac{d\sigma_{\gamma N}}{dt}(s,t) \right|_{t=t_0} \left|{\cal
I}_{A}(s,t)\right|^2. \label{forward-factorized-model}
\end{eqnarray}
In both expressions the nuclear integral continues to depend on the
actual recoil momentum $t$. These factorizations are schematic:
because ${\cal I}_A^\lambda$ depends on polarization, the numerical
calculation uses the spin-resolved sum in Eq.~(\ref{coherent}),
not a product of a fully spin-summed nucleon cross section and a
single polarization-independent attenuation factor. The full-$t$
treatment retains the $t$ dependence of the Regge propagators,
vertices, form factors, and interference terms. A comparison with
the forward-factorized approximation of Eq.~(\ref{forward-factorized-model})
therefore isolates the elementary finite-$t$ input only when the
same polarization-dependent nuclear integrals are used.

For an azimuthally symmetric nuclear density,
\begin{eqnarray}
\int_0^{2\pi}d\phi_b\, \exp\left(
 i\boldsymbol{\Delta}_t\cdot\boldsymbol{b}
\right) &=& 2\pi J_0(\Delta_t b), \label{bessel-reduction}
\end{eqnarray}
which produces the characteristic diffraction pattern in the
coherent cross section.

\subsection{Eikonal domain of the beam-axis trajectory}
\label{subsec:eikonal-domain}

The elementary Regge amplitude is evaluated at the physical momentum
transfer, whereas the nuclear attenuation is implemented along the
photon axis. We therefore retain only the acute laboratory production
angles for which replacing the actual tilted meson path by the
beam-axis trajectory remains within the adopted accuracy. The accepted
kinematic points satisfy
\begin{eqnarray}
\frac{\Delta_t(t;E_\gamma)}
     {|\boldsymbol{q}(t;E_\gamma)|}
&=&\sin\theta_{\gamma N}^{\rm lab}(t;E_\gamma)
\nonumber\\
&\leq&\sin\theta_{\rm eik}^{\rm lab}(A),
\label{eikonal-parameter}
\end{eqnarray}
or, equivalently,
\begin{eqnarray}
t_{\rm eik}(E_\gamma,A)\leq t\leq t_0(E_\gamma).
\label{eikonal-interval}
\end{eqnarray}
Here $\theta_{\rm eik}^{\rm lab}(A)$ is the largest angle allowed by
the density-weighted path criterion. With the five-percent tolerance
adopted below, the nuclei considered give
$\theta_{\rm eik}^{\rm lab}\simeq4.7^\circ$--$5.3^\circ$. The tilted-path comparison and the
determination of $t_{\rm eik}$ are given in
Appendix~\ref{app:eikonal-domain}.

\subsection{Reggeized elementary amplitudes}

\begin{figure}[]
\centering
\includegraphics[width=0.75\columnwidth]{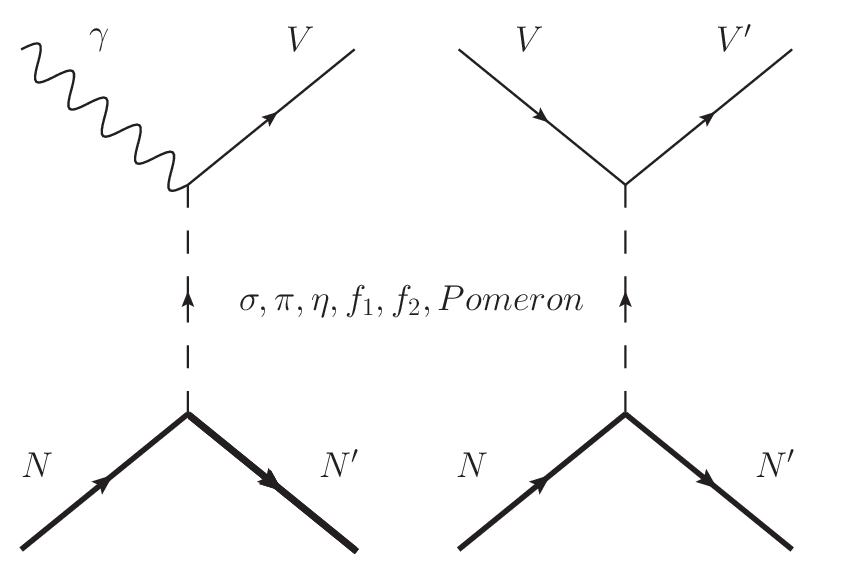}
\caption{ Representative $t$-channel exchange diagrams for the
elementary processes $\gamma(k) N(p)\to V(q)N(p')$ and $V(q)N\to
V(q_V)N$ entering the Glauber amplitude. The first diagram gives
the production amplitude $f_{\gamma N}^{\lambda}$, while the
second determines the forward elastic amplitude $f_{VN}^{\lambda}$
entering the optical theorem. } \label{fig1}
\end{figure}

\subsubsection{The $\gamma N\to VN$ amplitude}

The elementary photoproduction amplitude is related to the invariant
amplitude by
\begin{eqnarray}
f_{\gamma N}^{\lambda}(s,t)&=& \frac{\sqrt{MM^\prime}}
     {\sqrt{4\pi}\,(s-M^2)}
{\cal M}_{\gamma N}^{\lambda}(s,t),
\label{photo-amplitude}
\end{eqnarray}
where $M$ and $M^\prime$ are the initial and final nucleon masses.
The invariant amplitude is constructed from Reggeized $t$-channel
exchanges,
\begin{eqnarray}
{\cal M}_{\gamma N}^{\lambda} = {\cal M}_{\sigma}^{\lambda} +{\cal
M}_{\pi}^{\lambda} +{\cal M}_{\eta}^{\lambda} +{\cal
M}_{f_2}^{\lambda} +{\cal M}_{f_1}^{\lambda} +{\cal M}_{\mathbb
P}^{\lambda}, \label{photo-current}
\end{eqnarray}
where $\mathbb P$ denotes Pomeron exchange.
The scalar $\sigma(500)$ exchange is omitted in the $\phi$
channel, because the coupling of the predominantly nonstrange
$\sigma$ to the nearly pure $s\bar s$ state is OZI
suppressed.\footnote{The omission is also required for the forward
$\phi N$ amplitude to yield a positive total cross section through the
optical theorem.}
The interaction currents, Regge poles, and coupling constants
follow the elementary photoproduction models developed in
Refs.~\cite{omega2019,phi2017,guidal,btk2011,titov1999}. The
coupling constants and Regge phases used for the three vector
mesons are summarized in Table~\ref{tb1}.

\begin{table}[t]
\caption{
Coupling constants and Regge phases used in the elementary
$\gamma p\to Vp$ amplitudes. The common meson--nucleon couplings are
$g_{\sigma NN}=14.6$, $g_{\pi NN}=13.4$,
$g_{\eta NN}=2.3\,(3.53)$, $g_{f_2NN}=6.45$, and
$g_{f_1NN}=2.5$. The radiative couplings $g_{\gamma V\pi}$,
$g_{\gamma V\eta}$, $g_{\gamma V\sigma}$, and $g_{\gamma Vf_2}$ are
given in GeV$^{-1}$ and $g_{\gamma Vf_1}$ in GeV$^{-2}$; for
example, $g_{\gamma\rho f_2}=0.11~{\rm GeV}^{-1}=0.14/m_{f_2}$. The
value $g_{\gamma\phi f_1}=0.18~{\rm GeV}^{-2}$ was adopted in
Ref.~\cite{phi2017}. The Pomeron--quark couplings are
$\beta_u=\beta_d=2.07~{\rm GeV}^{-1}$ and
$\beta_s=1.6~{\rm GeV}^{-1}$.
}\label{tb1}
\begin{tabular}{ccccccl}
                      &$\rho^0$    & $\omega$   & $\phi$   &\\
\hline\hline
$g_{\gamma V\pi}$   &$0.254$     & $-0.69$     &$0.065$ &\\
phase                 &rot.         &rot.         &rot. &\\
\hline
$g_{\gamma V\eta}$   &$0.478$     & $0.136$     &$0.21$ &\\
phase                 &canon.         &canon.         &canon.&\\
\hline
$g_{\gamma V\sigma}$&$-0.235$    & $-0.17$    &$\approx0$ &\\
phase                 &rot.         & canon.     &canon. &\\
\hline
$g_{\gamma V f_2}$  &$0.11$      & $0.0376$      &$0.0173$ &\\
phase                 &canon.      & canon.     &canon. &\\
\hline
$g_{\gamma V f_1}$   &$0.54$      & $0.18$    &$0.12^{(\S)}$ &\\
phase                 &canon.      & canon.     &canon. &\\
\hline
$f_V$                   &5.2         & 15.6      &$-13.4^{(\ddag)}$ &\\
\hline
$\beta_q$   &($\beta_u,\,\beta_d)$& ($\beta_u,\,\beta_d$)&($\beta_u,\,\beta_s$) &\\
\hline\hline
\end{tabular}
\end{table}

For a meson $\varphi$ of spin $J$ and mass $m_J$, the Regge pole
is
\begin{eqnarray}
{\cal R}^\varphi(s,t)= {\pi\alpha'_\varphi\times {\rm phase} \over
\Gamma[\alpha_\varphi(t)+1-J] \sin[\pi\alpha_\varphi(t)]}
\left({s\over s_0}\right)^{\alpha_\varphi(t)-J},
\label{regge-pole}
\end{eqnarray}
with the trajectory $\alpha_J(t)= J+\alpha_J^\prime\left(t-m_J^2\right)$. The
slopes of the scalar and pseudoscalar trajectories are taken as
$\alpha_J^\prime=0.7~{\rm GeV}^{-2}$, while
$\alpha_{f_2}^\prime=0.9~{\rm GeV}^{-2}$. The $f_1$ trajectory is
chosen as $\alpha_{f_1}(t)=0.9+0.028\,t$, together with the
isoscalar nucleon form factor
\begin{equation}
F_{1NN}(t)=
\left(1-\frac{t}{m_A^2}\right)^{-2},
\qquad
m_A=1.08~{\rm GeV},
\end{equation}
as motivated by the anomalous axial-current contribution
\cite{kochelev}. For the Pomeron, the trajectory
$\alpha_{\mathbb P}(t)=1.08+0.25\,t$
is employed \cite{donn1992}.
The Regge phases are chosen as either the rotating phase (rot.)
$\exp[-i\pi\alpha_J(t)]$ or the canonical signature phase (canon.)
$\frac{1}{2}\left[(-1)^J+\exp[-i\pi\alpha_J(t)]\right]$, as
specified in Table~\ref{tb1}. These complex phases provide the
real and imaginary parts required for the elementary production
and scattering amplitudes.

For coherent production on an isoscalar nucleus, the leading
isovector $\pi$-exchange amplitudes from protons and neutrons
cancel in the isospin-symmetric limit. The $\pi$ term in
Eq.~(\ref{photo-current}) is accordingly omitted from the
isoscalar nuclear input, while it is included in the free-proton
comparison. This omission is also made in the present single-step
incoherent implementation, but is then an approximation rather than
an exact isospin cancellation: incoherent proton and neutron yields
are added at the cross-section level. The possible residual pion
contribution is a source of systematic uncertainty, especially in
the $\omega$ channel and for neutron-rich targets.  Regge-cut terms included in some free-nucleon
analyses are not included in the nuclear calculation.
The dominant contributions at forward angles then arise from the
natural-parity $\sigma$, $f_2$, and Pomeron exchanges. The
unnatural-parity $\eta$ and $f_1$ exchanges are included for
completeness but are generally small in the kinematic region considered
here.

    \begin{figure}[]
    \centering
    \includegraphics[width=8.5cm]{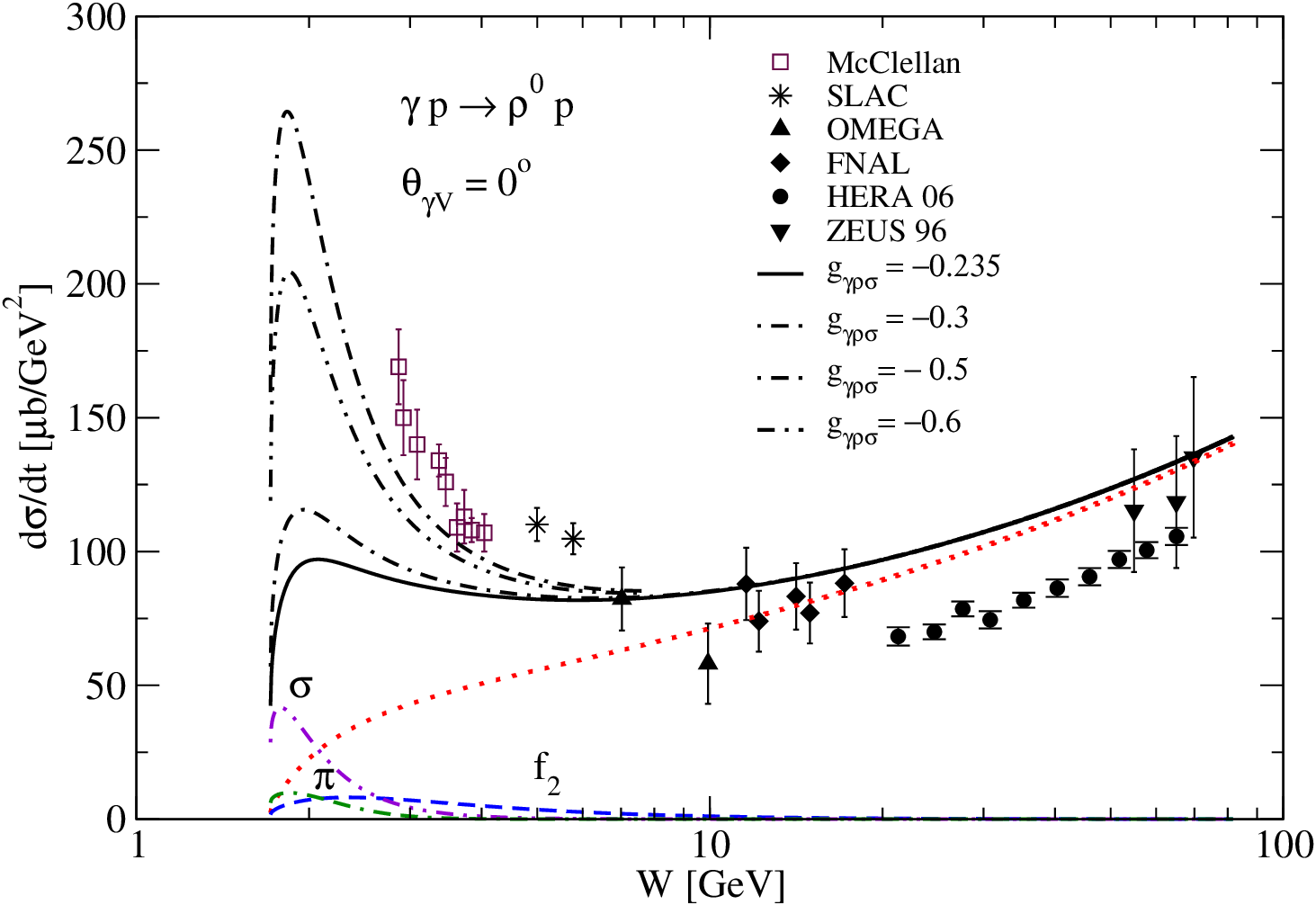}
    \\ \vspace{0.95cm}
    \includegraphics[width=8.5cm]{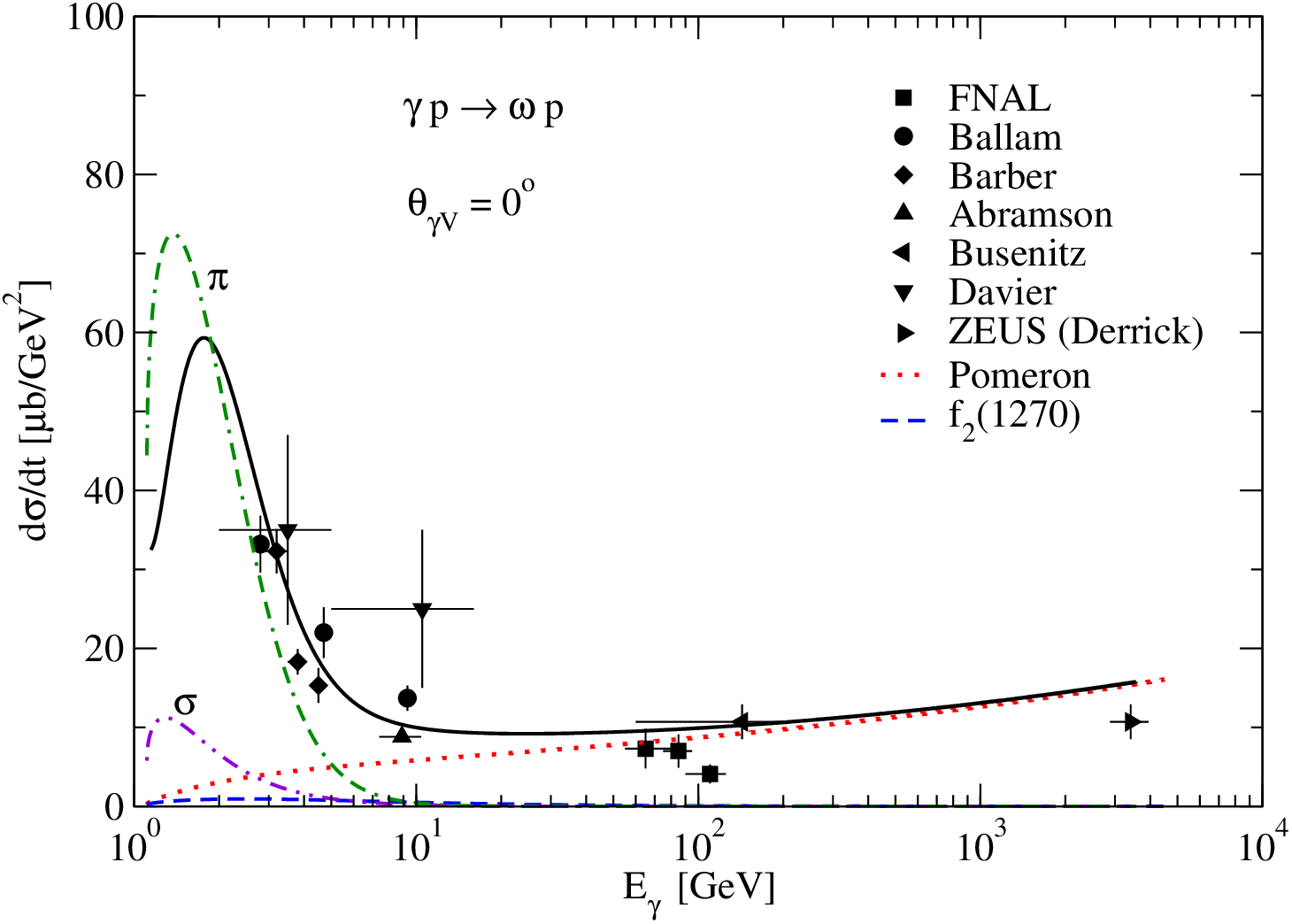}
    \\ \vspace{0.95cm}
    \includegraphics[width=8.5cm]{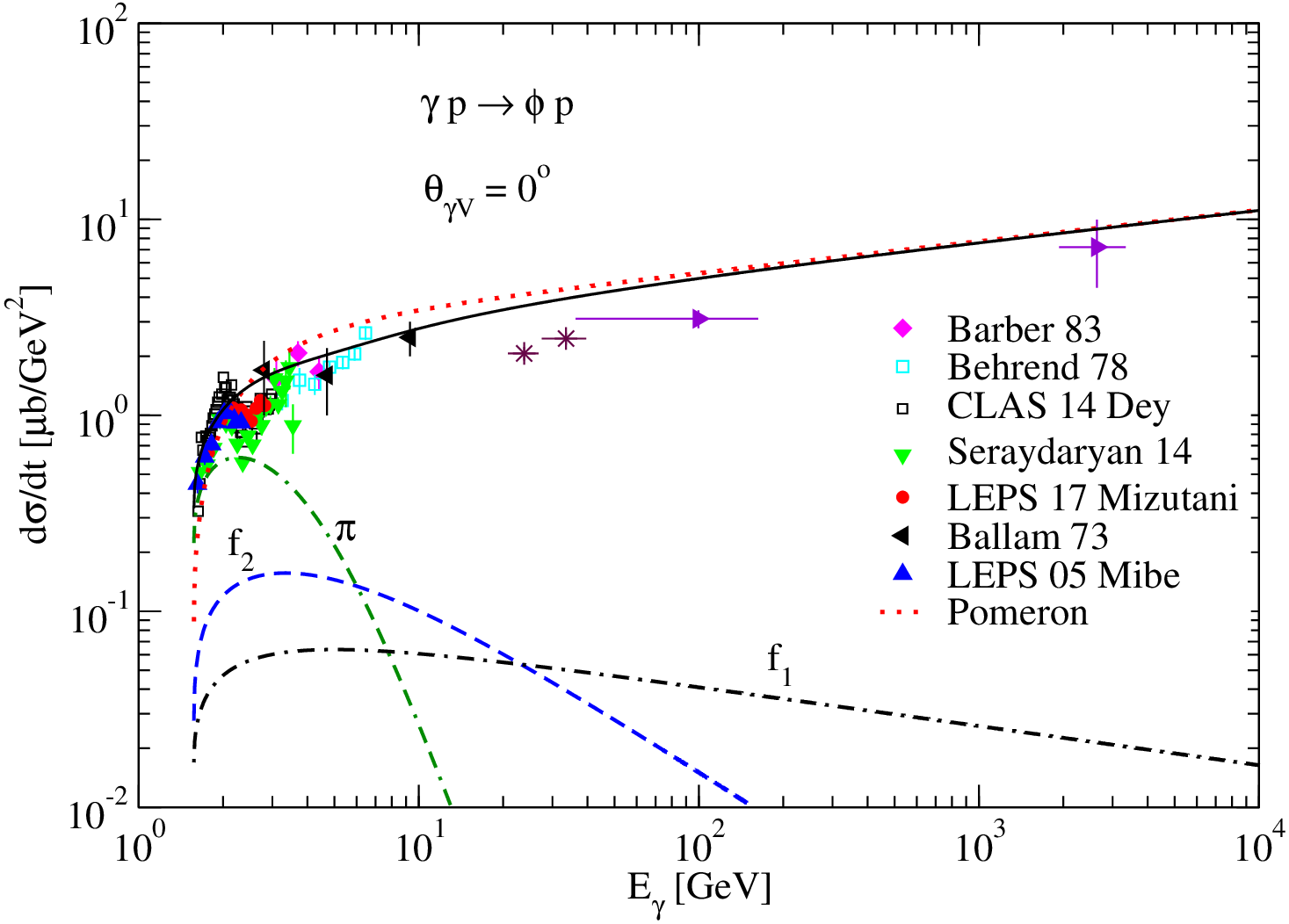}
    \caption{
    Differential cross sections for $\gamma p\to \rho^0 p$, $\gamma
p\to \omega p$, and $\gamma p\to \phi p$ at the production angle
$\theta_{\gamma V}=0^\circ$. The solid curves are obtained from
$d\sigma_{\gamma
N}/dt=1/4\sum_{S_i}\sum_{S_f}\left|f^\lambda_{\gamma
N}(s,t)\right|^2$ with the Reggeized production amplitude in Eq.
(\ref{photo-amplitude}) and serve as the elementary amplitudes
in the coherent and incoherent Glauber calculations in Eqs.
(\ref{coherent}) and (\ref{incoherent}). The red dotted curves show
the Pomeron contribution. The $\rho^0$ data are
taken from Ref.~\cite{McClellan1971} and from the compilation of
Ref.~\cite{frank2016}, which contains the SLAC \cite{park1972},
OMEGA \cite{aston1982}, FNAL \cite{egloff1979}, H1, and ZEUS data;
the H1 data at finite $|t|$ were extrapolated to $t=0$ in
Ref.~\cite{frank2016}. The $\omega$ data are taken from
Refs.~\cite{ballam73,breakstone,derrick} and from the compilation
of Ref.~\cite{omega2019}, and the $\phi$ data from
Ref.~\cite{ballam73} and the compilation of Ref.~\cite{phi2017}.
    }\label{fig2}
    \end{figure}

The two elementary reactions entering the Glauber calculation are
illustrated in Fig.~\ref{fig1}. Before being incorporated into the
nuclear integrals, the Reggeized photoproduction amplitudes are
compared with the forward $\gamma p\to\rho^0p$, $\gamma p\to\omega
p$, and $\gamma p\to\phi p$ data
\cite{McClellan1971,frank2016,park1972,aston1982,egloff1979,ballam73,breakstone,derrick}
in Fig.~\ref{fig2}.
Figure~\ref{fig2} shows the forward differential cross sections
for $\rho^0$, $\omega$, and $\phi$ photoproduction from the proton
target at $\theta_{\gamma V}=0^\circ$.
%
For $\rho^0$ photoproduction, the Reggeized amplitude describes
the overall trend of the world data, apart from the large
near-threshold enhancement reported by the Cornell experiment and
the highest-energy HERA data. The Cornell enhancement cannot be
reproduced by the $\sigma$ exchange without introducing an
unrealistically large $\gamma\rho\sigma$ coupling. Additional
strength from baryon resonances with masses around $2$ GeV may
contribute in this region.
We use
$g_{\gamma\rho\sigma}=-0.235~{\rm GeV}^{-1}$, which is consistent with
the $\rho^0$ yield extracted using the S\"oding line-shape analysis.
A somewhat larger magnitude,
$g_{\gamma\rho\sigma}=-0.3~{\rm GeV}^{-1}$, corresponds to the
Ross--Stodolsky extraction \cite{wu}. The former value is adopted
throughout the present calculation. In this channel, the
natural-parity exchanges $\sigma+f_2$ provide a larger contribution
than the unnatural-parity exchanges $\pi+\eta+f_1$.
For $\omega$ photoproduction, the large radiative coupling
associated with $\omega\to\pi^0\gamma$ enhances the pion-exchange
amplitude. In the free-proton reaction this contribution must be
moderated by the elastic Regge cuts, as discussed in
Ref.~\cite{omega2019}. For coherent production on an approximately isoscalar nucleus,
however, the leading isovector pion amplitudes from protons and
neutrons largely cancel. Such an amplitude cancellation does not
apply to the summed incoherent yields.
%
%
In the $\phi$ channel, where the $\sigma$ exchange is absent, the
dominance of natural-parity production is consistent
with the near-threshold LEPS observations, although those data do
not by themselves exclude a scalar-exchange contribution
\cite{mibe}.
A comparison of the $\rho^0$, $\omega$ and $\phi$ channels shows a
contrasting feature: $\sigma(500)$ dominance in the $\rho^0$
channel and $\pi$ dominance in the $\omega$ channel, while the
roles of the $\pi$ and $f_2$ mesons are apparent near the
threshold. The same coupling constants and Regge phases are kept fixed
for all nuclear targets, without readjustment to photonuclear
data.

\subsubsection{The forward $VN\to VN$ amplitude}

The attenuation of the produced meson is governed by the forward
$V(q)N\to V(q_V)N$ amplitude.  Within the present formulation,
Eq.~(\ref{optical-theorem}) gives the Regge-model estimate of the
polarization-dependent total $VN$ cross section.

The scattering amplitude is related to the invariant amplitude by
\begin{eqnarray}
f_{VN}^{\lambda}(s,t) &=&(\hbar c) \sqrt{\frac{q_V^{*}}{q^{*}}}\,
\frac{\sqrt{MM'}}{4\pi W} {\cal M}_{VN}^{\lambda}(s,t),
\label{vn-amplitude}
\end{eqnarray}
where $q^{*}$ and $q_V^{*}$ are the incident and final
vector-meson momentum magnitudes in the $VN$ c.m. system and
$W=\sqrt{s}$.  For the elastic process considered here,
$q_V^{*}=q^{*}$ and $M'=M$, so that the momentum-ratio factor is
unity.
The invariant $VN$ scattering amplitude is constructed using the
same Regge exchanges as those entering photoproduction,
\begin{eqnarray}
{\cal M}_{VN}^{\lambda}=
\frac{f_V}{e} \Big[ {\cal M}_{\sigma}^{\lambda} +{\cal
M}_{\eta}^{\lambda} +{\cal M}_{f_2}^{\lambda}
+{\cal
M}_{f_1}^{\lambda} +{\cal M}_{\mathbb P}^{\lambda} \Big],
\label{vn-current}
\end{eqnarray}
where the isovector $\pi$ exchange is omitted for the isoscalar
nuclear medium. The radiative coupling $g_{\gamma V\varphi}$
determines the coupling constant $g_{V\varphi V}$ at the
upper vertex of the scattering amplitude. By applying vector meson
dominance (VMD), this is replaced by the corresponding
vector-meson coupling. For instance, when $\varphi=f_2$:
\begin{eqnarray}
g_{Vf_2V}&=& \frac{f_V}{e}\, g_{\gamma Vf_2}. \label{vmd-coupling}
\end{eqnarray}
The radiative coupling $g_{\gamma\omega f_2} = 0.0376$ GeV$^{-1}$ in
Table~\ref{tb1}, together with the vector-meson decay constant
$f_\omega = 15.6$, gives $g_{\omega f_2\omega}=2.47/m_{f_2}\simeq1.94$
GeV$^{-1}$, which agrees with Ref.~\cite{Renner}.

Equation~(\ref{vmd-coupling}) relates only the hadronic-vertex
couplings; the full photoproduction amplitude is not replaced by the
VMD relation of Eq.~(\ref{vmd-relation}).
The complex Regge phases in Eq.~(\ref{vn-current}) determine both
${\rm Re}\,f_{VN}^{\lambda}$ and ${\rm Im}\,f_{VN}^{\lambda}$.
Consequently, $\alpha_{VN}^{\lambda}$ and $\sigma_{VN}^\lambda$
are calculated from the same polarization-dependent forward
amplitude rather than introduced as independent parameters.

    \begin{figure}[]
    \begin{center}
    \includegraphics[width=7cm]{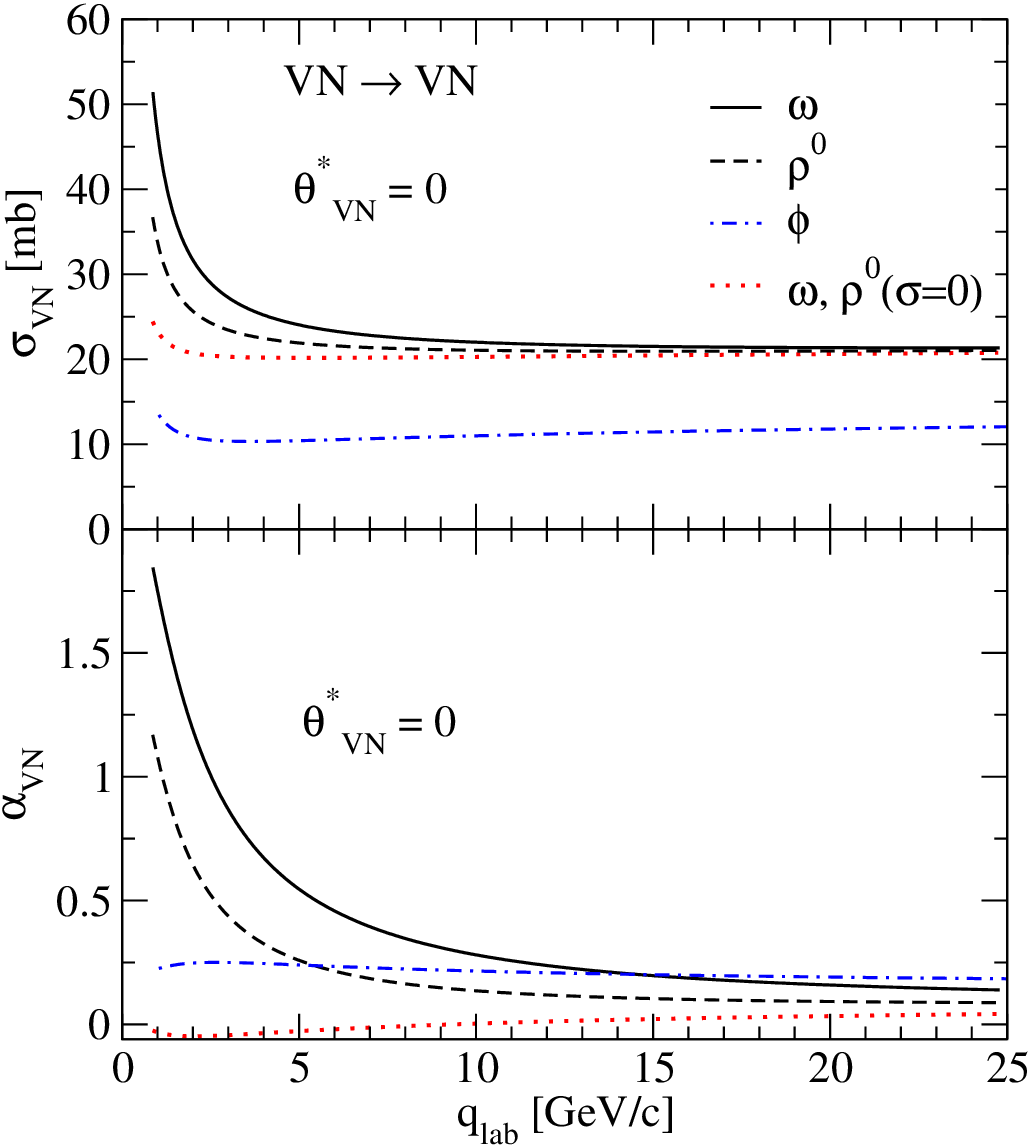}
    \end{center}
    \caption{
Momentum dependence of the polarization-averaged total cross
section $\sigma_{VN}$ (upper panel) and the ratio $\alpha_{VN}$
(lower panel) for forward elastic scattering at
$\theta_{VN}^{*}=0^\circ$. The total cross sections are evaluated
through the optical theorem in Eq.~(\ref{optical-theorem}) from
the forward elastic $VN\to VN$ amplitudes in
Eq.~(\ref{vn-amplitude}).  In both panels the solid, dashed, and
dash-dotted curves correspond to the $\omega N$, $\rho^0N$, and
$\phi N$ channels, respectively; the $\phi N$ result excludes the
$\sigma(500)$ exchange. The dotted curves show the results
obtained when the $\sigma(500)$ exchange is excluded from both the
$\rho^0N$ and $\omega N$ channels.
} \label{fig3}
    \end{figure}

Figure~\ref{fig3} shows the momentum dependence of $\sigma_{VN}$
and $\alpha_{VN}$ obtained from the Reggeized forward amplitudes.
Although the Glauber calculation keeps the vector-meson
polarization $\lambda$ explicit, the curves displayed in the figure
represent the polarization-averaged quantities for comparison with
the values commonly quoted in phenomenological analyses.
At laboratory momenta $p_{\rm lab}\simeq5$ GeV/$c$ and above,
the present calculation gives $\sigma_{\omega N}\simeq
\sigma_{\rho N}\simeq20$ mb and $\sigma_{\phi N}\simeq10$ mb.
Earlier analyses of nuclear $\rho^0$ photoproduction obtained
somewhat larger values. Bulos {\it et al.} extracted $\sigma_{\rho
N}=30^{+6}_{-4}$ mb from data at $E_\gamma=8.8$ GeV using a
two-parameter optical model \cite{bulos}, whereas Behrend {\it et
al.} found $\sigma_{\rho N}=26.8\pm2.4$ mb from measurements on
seven nuclear targets \cite{behrend1970}. The present Regge result
is smaller but remains of the same hadronic scale. Part of the
difference may be associated with the reaction kinematics and with
the VMD and nuclear parameterizations employed in the earlier
extractions. The result is also comparable with phenomenological
extractions of the $\omega N$ and $\phi N$ interactions from
coherent and incoherent photonuclear production
\cite{sibi2002,sibi2006,chudakov}. In particular,
Ref.~\cite{chudakov} emphasized that coherent and incoherent
production provide complementary information on the total cross
sections of transversely and longitudinally polarized vector
mesons.

The $\sigma(500)$ exchange produces the rapid low-momentum increase
in the $\rho^0N$ and $\omega N$ channels.  When it is omitted, the
two channels become nearly identical in this region; without the
$\sigma(500)$ exchange, $\sigma_{\omega N}$ and $\sigma_{\rho N}$ agree
within 0.4\% and $\alpha_{\omega N}$ and $\alpha_{\rho N}$ within 0.004
over the displayed range. At $p_{\rm lab}=1$ GeV/$c$, removing the $\sigma(500)$
exchange reduces $\sigma_{\omega N}$ from 47 to 23 mb and
$\alpha_{\omega N}$ from 1.75 to $-0.03$. Because $\pi$ exchange is
forbidden by $G$ parity in forward $\omega N\to\omega N$ scattering,
the low-momentum $\omega N$ attenuation is governed by the
$\sigma(500)$ exchange, whereas near-threshold $\gamma N\to\omega N$
production is dominated by $\pi$ exchange.

\subsection{Nuclear density distributions}

With $r=\sqrt{b^2+z^2}$, where $b$ and $z$ are the impact parameter
and longitudinal coordinate, respectively, nuclei with $A>15$ are
described by the Woods--Saxon density
\begin{eqnarray}
\varrho_A(r)&=& \frac{\varrho_0}{1+\exp[(r-R)/a]},
\label{woods-saxon}
\end{eqnarray}
with
\begin{eqnarray}
R&=&\left(1.28A^{1/3} -0.76 +0.8A^{-1/3} \right) {\rm (fm)},
\label{nuclear-radius}
\end{eqnarray}
and $a=\sqrt{3}/3~{\rm fm}$. The normalization constant $\varrho_0(A)$ is fixed by
$\int d^3r\,\varrho_A(r)=A$.

For light nuclei, we use the harmonic-oscillator form
\cite{sibi2002,dalkarov}
\begin{eqnarray}
\varrho_A(r)=
\frac{1}{(R\sqrt{\pi})^3} \left[ 4+
\frac{2(A-4)r^2}{3R^2} \right]
\exp\left(-\frac{r^2}{R^2}\right),
\label{light-density}
\end{eqnarray}
where $R=\sqrt{2.5}~{\rm fm}\simeq1.58$ fm, as in Ref.~\cite{sibi2002}.

\subsection{Incoherent vector-meson production}

For the incoherent reaction $\gamma A\to VX$, we use the single-step
optical-limit expression
\cite{sibi2002,sibi2006,chudakov}
\begin{eqnarray}
&&\frac{d\sigma_{\gamma A}^{\rm inc}}{dt} =
\frac{1}{4}\sum_{\lambda_\gamma,s_N}
\sum_{\lambda,s_N'}
\left|f_{\gamma N}^{\lambda}(s,t)\right|^2
\int d^2b \int_{-\infty}^{\infty}dz\,\varrho_A(b,z)
\nonumber\\
&&\hspace{1cm}\times\exp\left[-\sigma_{VN}^\lambda \int_z^\infty
dz'\,\varrho_A(b,z')\right]. \label{incoherent}
\end{eqnarray}
The compact notation of
Eq.~(\ref{abbreviated-production-amplitude}) is adopted, with the
spin sums shown explicitly. Only excitation of a single nucleon is included,
and Pauli blocking is neglected. The exponential represents the
survival probability of a
vector meson produced at $(b,z)$ as it leaves the nucleus. Since the
cross section rather than the amplitude is attenuated in
Eq.~(\ref{incoherent}), the factor $1/2$ present in the coherent
amplitude does not appear here.
In the absence of final-state interactions,
$\sigma_{VN}^\lambda\to0$, Eq.~(\ref{incoherent}) reduces to
$A\left({d\sigma_{\gamma N}}/{dt}\right)$.

The coherent contribution is concentrated near the minimum momentum
transfer, where the nucleus is least likely to be excited. The
incoherent contribution becomes increasingly important as $-t$
increases and nuclear breakup is allowed. Pauli blocking can be
relevant very close to the forward limit, whereas experimental
incoherent samples commonly suppress the coherent peak through their
kinematic selection. Because the transparencies in Sec.~IV are
reported here as forward optical-limit quantities at $t=t_0$, their
comparison with acceptance-integrated measurements should be regarded
as phenomenological; a fully differential treatment would fold the
Pauli factor and the experimental cuts into Eq.~(\ref{incoherent}).
Equations~(\ref{coherent}) and (\ref{incoherent}), together with the
Reggeized amplitudes in Eqs.~(\ref{photo-current}) and
(\ref{vn-current}), form the basis of the following calculations.

\section{Analysis of nuclear cross sections}
\label{sec:cross-sections}

We apply the formalism of Sec.~II to $\rho^0$, $\omega$, and $\phi$
photoproduction from nuclei.  The results are examined as functions of
mass number, momentum transfer, and photon energy, with coherent and
incoherent production, transverse and longitudinal polarization, and
Pomeron and ordinary meson exchanges displayed separately.  The
incoherent contribution is evaluated in the single-step optical-limit
approximation of Eq.~(\ref{incoherent}). Near-threshold information
on the $VN$ interaction encoded in the scattering length
\cite{Strakovsky2020} cannot be compared directly within the present
Regge framework, whose extrapolation to low energies is not
quantitatively controlled, and is therefore not pursued here.

The complete Reggeized $\gamma N\to VN$ amplitude enters at the
external momentum transfer, so its exchange and helicity content is
carried directly into the nuclear cross section.  This is useful in
the forward region, where GlueX spin-density matrix elements for
$\rho^0$ and $\phi$ production support approximate $s$-channel
helicity conservation and natural-parity dominance
\cite{gluex-rho2023,gluex-phi2025}. Accordingly, the longitudinal
fraction is smallest at $t=t_0$, of order $10^{-5}$--$10^{-4}$ for the
kinematics considered below, and increases with $-t'=-t+t_0$, because
the transition $\lambda_\gamma=\pm1\to\lambda=0$ requires one unit of
$s$-channel helicity flip, so that
$|f_{\gamma N}^{\lambda=0}|^2\propto -t'$ at small $-t'$. Over the
momentum-transfer ranges of Figs.~\ref{fig5} and \ref{fig8} it reaches
approximately $10^{-2}$.  Pomeron exchange becomes leading
at high energy, whereas ordinary trajectories remain relevant near
the lower end of the experimental energy range. For coherent
production from nearly isoscalar nuclei, cancellation of the leading
isovector pion-exchange amplitudes increases the relative
importance of isoscalar exchanges and the Pomeron. Incoherent
production is treated with the same isoscalar-only elementary input.
Including the $\pi$-exchange term, which is not cancelled in
incoherent production, increases the forward $\gamma N\to\omega N$
cross section at $t=t_0$, for either sign of the isovector coupling,
i.e., on the proton or the neutron, by factors of about 6.7, 2.1, and 1.2 at
$E_\gamma=1.12$, 3.9, and 6.8 GeV, respectively, but changes the
carbon-normalized transparencies by less than $2\times10^{-5}$ in
absolute value,
because the transparency ratio depends on the production amplitude
only through the polarization weights. The omitted contribution
therefore affects the absolute incoherent $\omega$ cross sections but
not the transparency ratios of Sec.~\ref{sec:transparency}.

The $\rho^0$ and $\omega$ have nearly equal masses, and the present
forward amplitudes give comparable $VN$ total cross sections at
matched momenta (Fig.~\ref{fig3}); their parent-meson attenuation is
therefore expected to be similar. Their nuclear responses differ,
however, because of their isospin and elementary production
mechanisms. The $\rho^0$ channel additionally permits a direct test of
a local-density mass shift in the coherent propagation phase. The
heavier, predominantly $s\bar s$ $\phi$ provides a separate test of
threshold kinematics and OZI suppression
\cite{omega2019,phi2017}. These channel-specific features organize the
following analyses; decay-channel effects relevant to the measured
transparencies are discussed in Sec.~IV.

\subsection{$\rho^0$ photoproduction}

The $\rho^0$ channel is especially relevant to in-medium dynamics
because the light nonstrange vector meson is closely connected with
the pattern of chiral-symmetry breaking. Brown--Rho scaling and QCD
sum-rule analyses have motivated a downward shift of the vector-meson
mass with increasing density, while hadronic many-body calculations
also predict substantial collision broadening and redistribution of
spectral strength
\cite{brownrho,hatsudalee,peters,post,leupold}. These effects may be
most pronounced in the interior of heavy nuclei. Their quantitative
size remains model dependent, but coherent $\rho^0$ production is
sensitive to the real in-medium propagation phase through the
interference among different production points.

At forward angles and high energies, the elementary reaction is
predominantly transverse and dominated by natural-parity exchange
\cite{gluex-rho2023}. The strong photon--$\rho^0$ coupling also makes
initial-state shadowing important for coherent production from heavy
nuclei \cite{yennie,bauer,frank2016}. The STAR and ALICE measurements
therefore test both the diffractive production amplitude and the
shadowing correction \cite{star1,star2,star3,alice}.

Another advantage of our model is that it allows changes in the
coupling constants and meson masses inside the nucleus to be
investigated at the amplitude level. In the calculation below, all
coupling constants and the vacuum $\gamma N\to\rho^0N$ and
$\rho^0N\to\rho^0N$ amplitudes are kept unchanged, and only the
local-density mass shift
\begin{eqnarray}
m_\rho^*(r) = m_\rho\left[1-C_\rho
\frac{\varrho_A(r)}{\varrho_{\rm sat}}\right],
\quad \varrho_{\rm sat}=0.16~{\rm fm}^{-3}, \label{rho-local-mass}
\end{eqnarray}
is introduced. The parameter $C_\rho$ specifies the fractional mass
reduction at nuclear saturation density. No additional
density-dependent collision width is added; the absorptive propagation
continues to be determined by the forward $\rho N$ amplitude.
The real part of the forward amplitude already contributes a dispersive
phase through $\alpha_{\rho N}^{\lambda}$ \cite{eletsky}. We use
$C_\rho$ to test the sensitivity to an additional Brown--Rho mass
reduction. At $\varrho_{\rm sat}$ and $p_\rho=7.4$ GeV/$c$,
$C_\rho=0.15$ gives a phase per unit length of $0.057~{\rm fm}^{-1}$,
compared with $0.030~{\rm fm}^{-1}$ from the dispersive term.
For a given density profile, the additional phase decreases as
$1/p_\rho$ at high momentum (Appendix~\ref{app:rho-mass-phase}).

The mass shift and finite-coherence shadowing can be incorporated in a
common coherent nuclear integral. After the azimuthal reduction in
Eq.~(\ref{bessel-reduction}),
\begin{eqnarray}
&&{\cal I}_{A,\rho}^{\lambda}(s,t) =2\pi\int_0^\infty
b\,db\,J_0(\Delta_t b)
\int_{-\infty}^{\infty}dz\,\varrho_A(b,z)e^{i\Delta_l z}
\nonumber\\&&\hspace{0.5cm}\times
S_{{\rm sh},\rho}^{\lambda_\gamma}(b,z;s)
\exp\left[-\Omega_\rho^\lambda(b,z;s)+i\chi_m(b,z)\right],
\label{rho-coherent-mass}
\end{eqnarray}
where the final-state opacity is
$\Omega_\rho^\lambda(b,z;s) = \frac{1}{2}
\left(1-i\alpha_{\rho N}^\lambda(s)\right)
\sigma_{\rho N}^\lambda(s)T_z(b,z)$, and $\chi_m(b,z)$ is the real
phase accumulated along the outgoing path through the local-density
mass shift of Eq.~(\ref{rho-local-mass}),
\begin{eqnarray}
\chi_m(b,z)&=&\frac{1}{\hbar c}\int_z^\infty dz'\,
\left[p_\rho^*(b,z')-p_\rho\right]
\nonumber\\
&\simeq&\frac{1}{2p_\rho\hbar c}\int_z^\infty dz'\,
\left[m_\rho^2-m_\rho^{*2}(b,z')\right],
\label{chi-m-def}
\end{eqnarray}
where $p_\rho^*=(E_\rho^2-m_\rho^{*2})^{1/2}$ is the local in-medium
momentum at fixed energy; $\chi_m$ vanishes for $C_\rho=0$.
The initial-state shadowing factor is
\begin{eqnarray}
S_{{\rm sh},\rho}^{\lambda_\gamma}(b,z;s)=
\exp\Big[-\frac{1}{2}\sigma_{\rho N,{\rm sh}}^{\lambda_\gamma}(s)
\int_{z-l_{c,\rho}}^z dz'\,\varrho_A(b,z')\Big].
\label{rho-shadow} \nonumber\\
\end{eqnarray}
It is set to unity when initial-state shadowing is omitted. For a real
photon, the vacuum coherence length of its vector-meson component is
\begin{eqnarray}
l_{c,V} &=& \frac{2E_\gamma}{m_V^2}\,,
\label{l_coh}
\end{eqnarray}
which follows from $l_{c,V}=2\nu/(Q^2+m_V^2)$ at $Q^2=0$. For the
mass-shift curves, $l_{c,\rho}$ in Eq.~(\ref{rho-shadow}) is
replaced by the production-weighted $l_{c,\rho}^*$ specified in
Appendix~\ref{app:rho-mass-phase}, where the WKB derivation of
Eq.~(\ref{chi-m-def}) and its explicit form in terms of the nuclear
thickness functions are also given.

For the energy scan, the target-rest-frame photon energy is expressed
through $W_{\gamma N}=\sqrt{s_{\gamma N}}$ as
$E_\gamma(W_{\gamma N})=(W_{\gamma N}^2-M_N^2)/(2M_N)$ in the
static-nucleon approximation. The coherent cross section is integrated
over the forward region that satisfies both the trajectory-accuracy
criterion and a numerical $-t$ cutoff,
\begin{eqnarray}
\sigma_{\gamma A}^{\rm coh}(W_{\gamma N}) &=& \int_{t_{\rm
lower}(W_{\gamma N},A)}^{t_0(W_{\gamma N})}dt
\frac{d\sigma_{\gamma A}^{\rm
coh}}{dt}(W_{\gamma N},t),
\label{tcs-rho}\\
t_{\rm lower}(W_{\gamma N},A) &=&
\max\Big[t_{\rm back}(W_{\gamma N}),\,
 t_{\rm eik}(W_{\gamma N},A),
\nonumber\\
&&\qquad -0.15~{\rm GeV}^{2}\Big].
\label{tcs-rho-lower}
\end{eqnarray}
Thus, $-t\leq0.15~{\rm GeV}^{2}$ and the five-percent
beam-axis eikonal criterion are imposed simultaneously. The $-t$
cutoff is a numerical integration bound, not a consequence of the
eikonal tolerance. Since the coherent cross section is concentrated
at $-t\lesssim0.05$ GeV$^2$, the cutoff changes the integrated values
by less than 0.2\%, and the results are equivalent to the full $t$
integration used in Ref.~\cite{frank2016}.
Here $t_{\rm back}$ denotes the backward endpoint of the physical
free-nucleon two-body $t$ interval used in the numerical kinematics.
Equations~(\ref{rho-local-mass})--(\ref{tcs-rho-lower})
therefore provide the common framework for the mass-shift and
shadowing tests discussed below.

\begin{figure}[]
\centering
\includegraphics[width=0.95\columnwidth,clip]{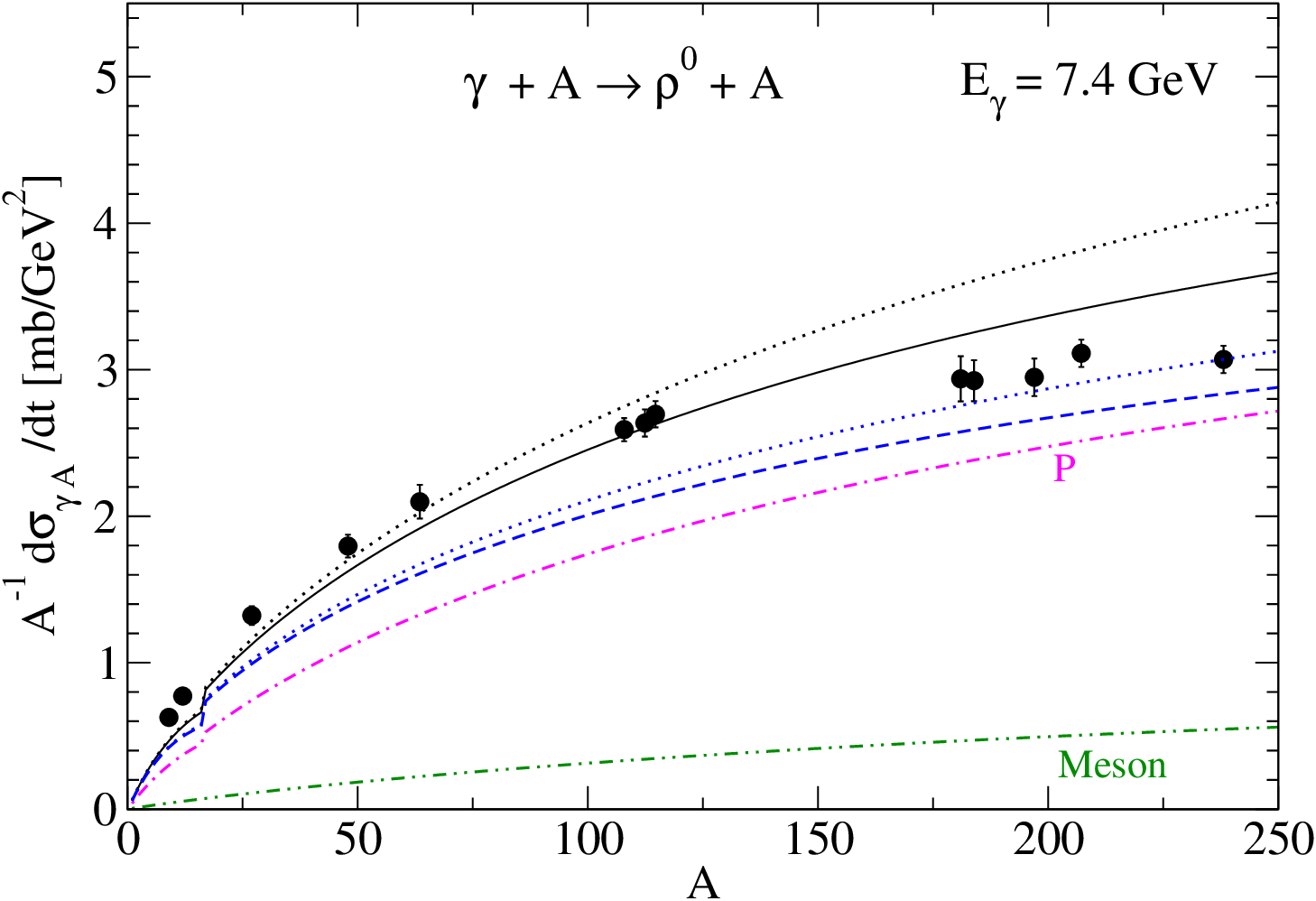}
\caption{ $A$ dependence of the coherent cross section for $\gamma
A\to\rho^0 A$ at $E_\gamma=7.4$ GeV and $t=t_0$. Solid curve:
vacuum $\rho^0$ mass without shadowing; dotted curve:
local-density mass shift with $C_\rho=0.15$, i.e.,
$m_\rho^*(\varrho_{\rm sat})=0.85m_\rho$, without shadowing; blue
dashed curve: the solid curve with initial-state photon shadowing,
Eq.~(\ref{rho-shadow}), with $\sigma_{\rho N,{\rm sh}}=5$ mb; blue
dotted curve: shadowing and mass shift combined. The magenta and
green curves, labeled P and Meson, show the Pomeron and
meson-exchange contributions to the solid curve, respectively.
Data are taken from Ref.~\cite{Alvensleben}; additional
measurements of the mass-number dependence are reported in
Ref.~\cite{McClellan1971}. } \label{fig4}
\end{figure}
\begin{figure}[]
\centering
\includegraphics[width=0.98\columnwidth,clip]{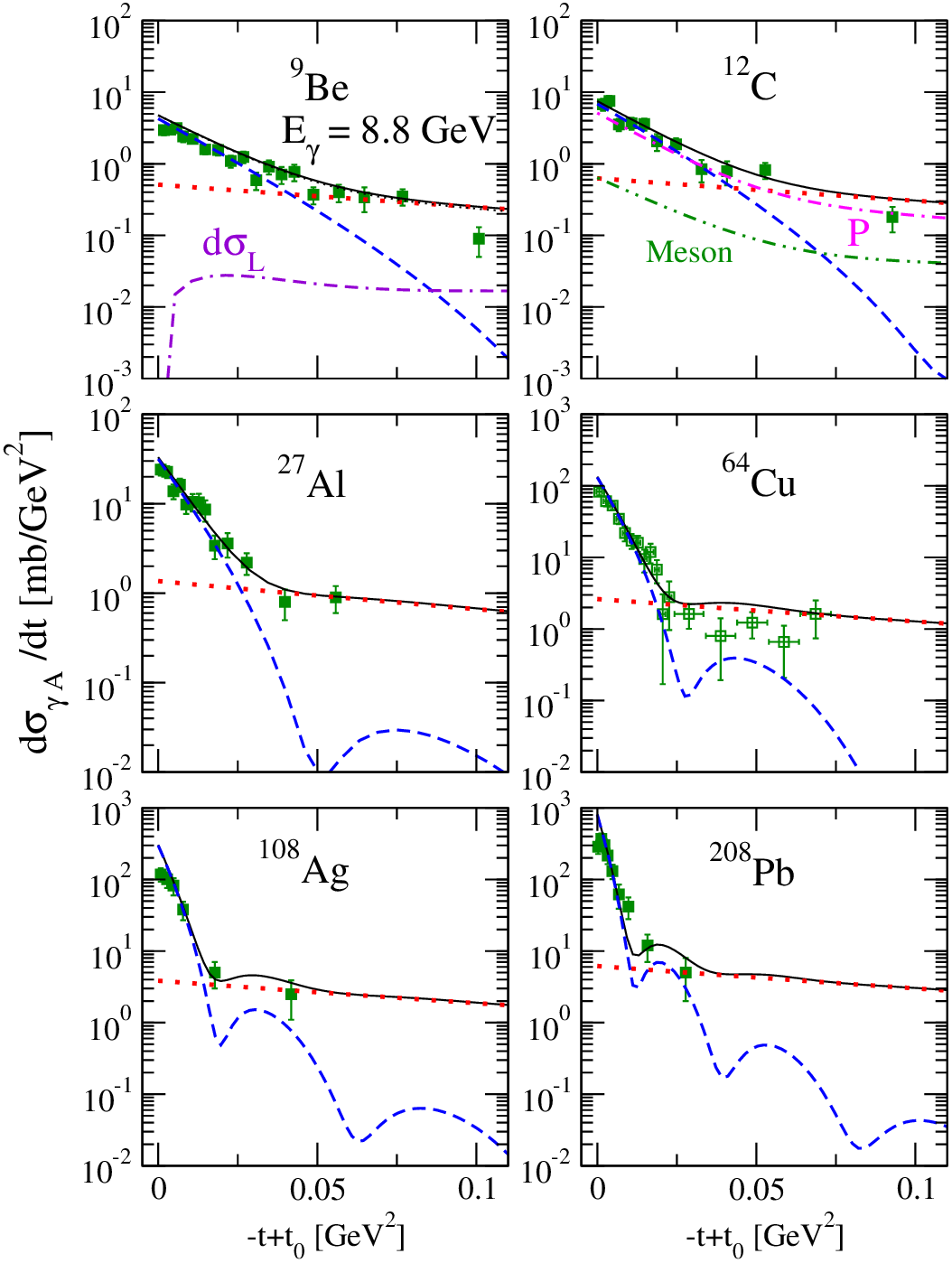}
\caption{The $-t+t_0$ dependence of the differential cross section
for $\gamma A\to\rho^0 X$ at $E_\gamma=8.8$ GeV, where
$-t+t_0\simeq\Delta_t^2$ by Eq.~(\ref{static-t}). Woods--Saxon
density distributions describe the nuclear targets. For $^{9}$Be,
the longitudinal contribution is shown separately and is
suppressed by approximately two orders of magnitude relative to
the transverse contribution. For $^{12}$C, the Pomeron- and
meson-exchange contributions are also displayed separately. The
results obtained with $C_\rho=0.15$ (not shown) are nearly
indistinguishable from the vacuum-mass curves on the logarithmic
scale. The $^{64}$Cu data are taken from Ref.~\cite{bulos}, and
the remaining data from Ref.~\cite{bulos1}. The data, given as
functions of $-t$ in these references, are shifted by the forward
value $t_0=-0.0012$ GeV$^2$.}  \label{fig5}
\end{figure}
\begin{figure}[]
\centering
\includegraphics[width=0.95\columnwidth,clip]{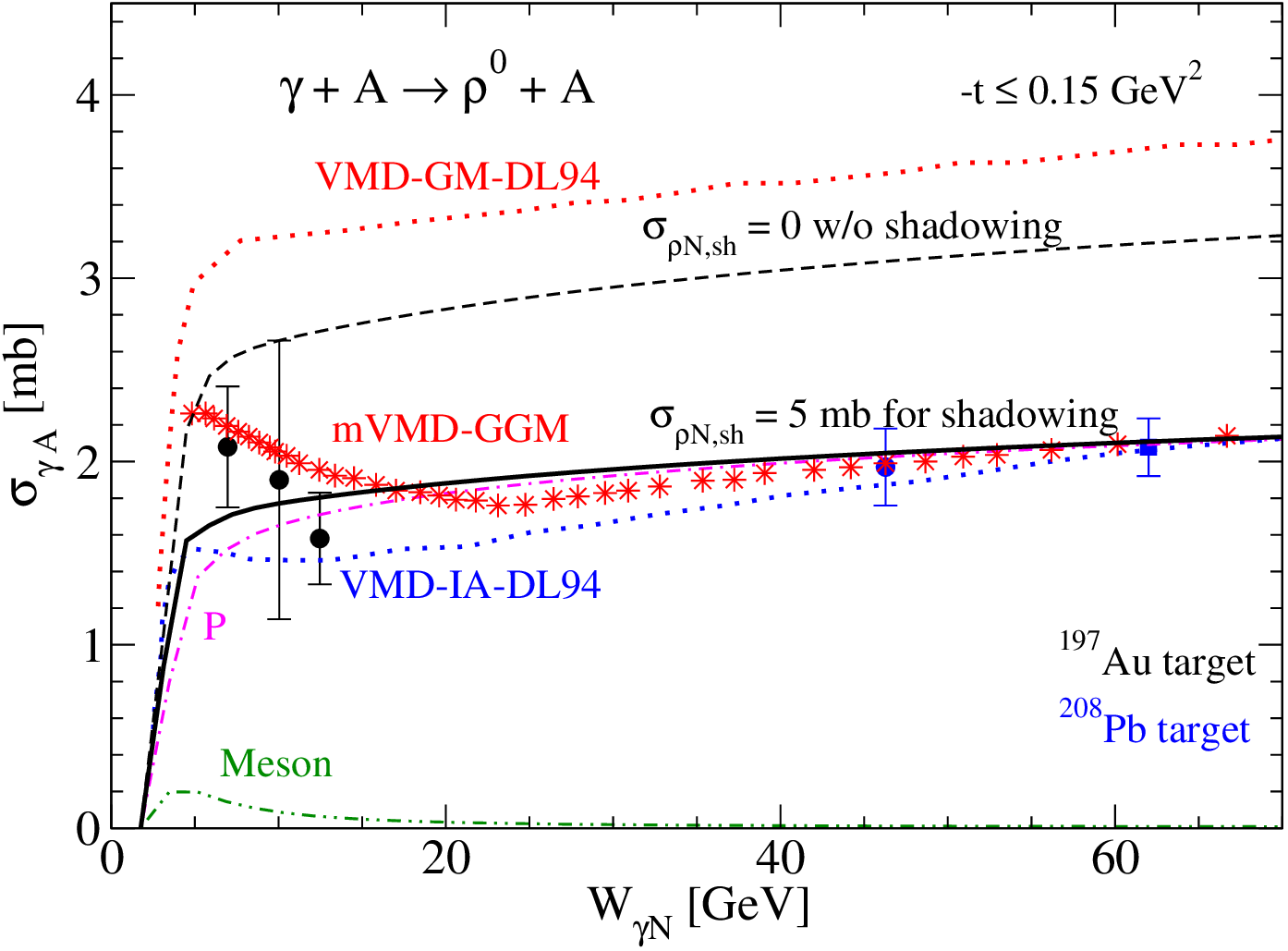}
\caption{ Energy dependence of coherent $\rho^0$ photoproduction
from $^{197}$Au and $^{208}$Pb as a function of the
photon--nucleon c.m. energy $W_{\gamma N}$. The coherent cross
sections are obtained by integrating $d\sigma_{\gamma A}^{\rm
coh}/dt$ over the range in Eqs.~(\ref{tcs-rho}) and
(\ref{tcs-rho-lower}); the numerical cutoff $-t\leq0.15~{\rm
GeV}^{2}$ changes them by less than 0.2\%. The black dashed curve
represents the present result without $\gamma$--$\rho^0$
shadowing, whereas the black solid curve includes
Eq.~(\ref{rho-shadow}) with $\sigma^{\lambda_\gamma}_{\rho N,{\rm
sh}}=5$ mb. For comparison, the red dotted curve shows the
Glauber--VMD result, the blue dotted curve the VMD
impulse-approximation result, and the starred curve the
modified-VMD Gribov--Glauber result of Ref.~\cite{frank2016}. The
data are the photonuclear cross sections extracted in
Ref.~\cite{frank2016} from the STAR measurements for Au
\cite{star1,star2,star3} and the ALICE measurement for Pb
\cite{alice}. The corresponding $C_\rho=0.15$ curves overlap the
vacuum-mass results within the line width. } \label{fig6}
\end{figure}

Figure~\ref{fig4} presents the mass-number dependence of coherent
$\rho^0$ production at $E_\gamma=7.4$ GeV. The Pomeron and meson
contributions are displayed separately. The Pomeron controls the
cross section in this energy region, while meson exchange gives a
smaller correction. Without shadowing, the additional real phase for $C_\rho=0.15$
increases the forward cross section for $^{208}$Pb by about $12\%$.
At this energy the coherence length is
$l_c\simeq4.9$ fm, and the shadowing factor of
Eq.~(\ref{rho-shadow}) with $\sigma_{\rho N,{\rm sh}}=5$ mb lowers
the cross sections by 10--21\%, from light nuclei to $^{208}$Pb.
Shadowing brings the calculated $A$ dependence closer to the measured
one, although the vacuum-mass curve then lies below the data. Adding
the mass shift brings the heavy-nucleus cross sections closer to the
data in magnitude but makes the rise with $A$ too steep.
The calculated cross section is almost entirely transverse, with
the longitudinal contribution suppressed by approximately five
orders of magnitude. At $E_\gamma=7.4$ GeV, the corresponding
$\rho^0$ momentum is $p_{\rm lab}\simeq7.4$ GeV/$c$, for which the
present Regge calculation gives $\sigma_{\rho N}\simeq21.4$ mb, as
shown in Fig.~\ref{fig3}. This value is somewhat smaller than, but
of the same hadronic scale as, $\sigma_{\rho N}=26.8\pm2.4$ mb
extracted from nuclear photoproduction data in an earlier
Glauber--VMD analysis \cite{behrend1970}.

The momentum-transfer dependence for several nuclei is displayed
in Fig.~\ref{fig5}. The $C_\rho=0.15$ results, not shown in
Fig.~\ref{fig5}, increase the forward cross section by about 8\% for
$^{208}$Pb and 1\% for $^{12}$C and partly fill the diffraction minima,
while the positions of the maxima remain unchanged. For the $^{12}$C
calculation, for instance, the eikonal
condition $\theta_{\rm eik}^{\rm lab}=5^\circ$ corresponds to
$-t+t_0\leq0.59$ GeV$^2$, with an upper limit
$-t_{\rm max}\simeq0.59$ GeV$^2$. The calculated cross section is
therefore restricted to the region where the straight-line eikonal
approximation remains valid within the adopted 5$\%$ tolerance. The
coherent contribution exhibits the expected nuclear diffraction
pattern, with the positions of the minima and secondary maxima
shifting toward smaller momentum transfer as the nuclear radius
increases.
%
%
%
For carbon, the figure also shows the separate Pomeron and meson contributions.

Figure~\ref{fig6} gives the coherent cross sections for $^{197}$Au
and $^{208}$Pb as functions of $W_{\gamma N}$. The cross sections are
integrated over the energy- and target-dependent interval of
Eqs.~(\ref{tcs-rho}) and (\ref{tcs-rho-lower}).
The explicit Reggeized production amplitude
sets both the energy and momentum-transfer dependences. As in
Fig.~\ref{fig5}, the $C_\rho=0.15$ curves are practically
indistinguishable from their vacuum-mass counterparts; the pronounced
mass-shift sensitivity found in the heavy-target $A$ dependence of
Fig.~\ref{fig4} does not persist in this energy scan. At high photon
energies, $\Delta_l\simeq m_\rho^2/(2k_0)$ becomes small, and the
longitudinal phase factor $e^{i\Delta_lz}$ has little influence on the
result.

With shadowing switched off, replacing $Q_l$ by the signed free-nucleon
value $q_z-k$ in the nuclear phase lowers the integrated coherent
$\rho^0$ cross section by $10.5\%$ for $^{12}$C at $W=3$ GeV and by
$1.2\%$ or less for $^{197}$Au at $W=10$ and 46 GeV, with the same
$-t\leq0.15~{\rm GeV}^2$ integration and eikonal cut.

Photon shadowing is represented by the finite-coherence factor in
Eq.~(\ref{rho-shadow}). The calculation employs a fixed effective
shadowing cross section $\sigma_{\rho N,{\rm sh}}=5$ mb, chosen to
reproduce the STAR and ALICE coherent cross sections.
This value is a phenomenological input for the coherent
high-energy amplitude and is not derived from the forward $\rho N$
amplitude, whose total cross section is about four times larger. It
should be distinguished from the prescription used for the
transparencies in Sec.~\ref{sec:transparency}, where the shadowing
strength is set equal to the transverse Regge $\sigma_{VN}^{T}$ at the
produced-meson energy. The dashed curve omits initial-state shadowing,
whereas the solid curve
includes it and gives a better account of the measurements. As the
exchange decomposition of the elementary amplitude in Fig.~\ref{fig2}
shows, Pomeron exchange becomes the principal production mechanism
for $W_{\gamma N}$ above approximately $10$ GeV, as expected for
diffractive production \cite{yennie,bauer}.

For comparison, Fig.~\ref{fig6} also displays the Glauber--VMD,
impulse-approximation, and modified-VMD Gribov--Glauber results of
Ref.~\cite{frank2016}. Nuclear multiple scattering substantially
reduces the impulse-approximation cross section, while fluctuations of
the hadronic photon component, represented there by a probability
distribution $P(\sigma_{VN})$, improve the energy dependence.

\subsection{$\omega$ photoproduction}

The $\omega$ channel is distinguished by its isoscalar character and
narrow vacuum width.  In photonuclear measurements, the radiative
$\omega\to\pi^0\gamma$ mode provides a useful experimental tag
\cite{trnka-elsa,kotulla-elsa,nanova-elsa}.  For the production
mechanism, the more distinctive feature is the isospin dependence of
pion exchange.  The large $\gamma\omega\pi$ coupling produces a
strong contribution on the proton, but the proton and neutron terms
largely cancel in coherent production from a nearly isoscalar nucleus.
The nuclear reaction consequently emphasizes the isoscalar Regge
trajectories and the Pomeron, a separation that is explicit in the
present amplitude-level calculation \cite{omega2019}.

A downward in-medium $\omega$ mass shift at normal nuclear density is
not established unambiguously; its sign and magnitude remain more
model dependent than the collision broadening inferred from nuclear
attenuation \cite{leupold,nanova-elsa,kotulla-elsa}. We therefore
retain the vacuum $\omega$ mass in the calculations presented below.

\begin{figure}[]
\centering
\includegraphics[width=0.9\columnwidth,clip]{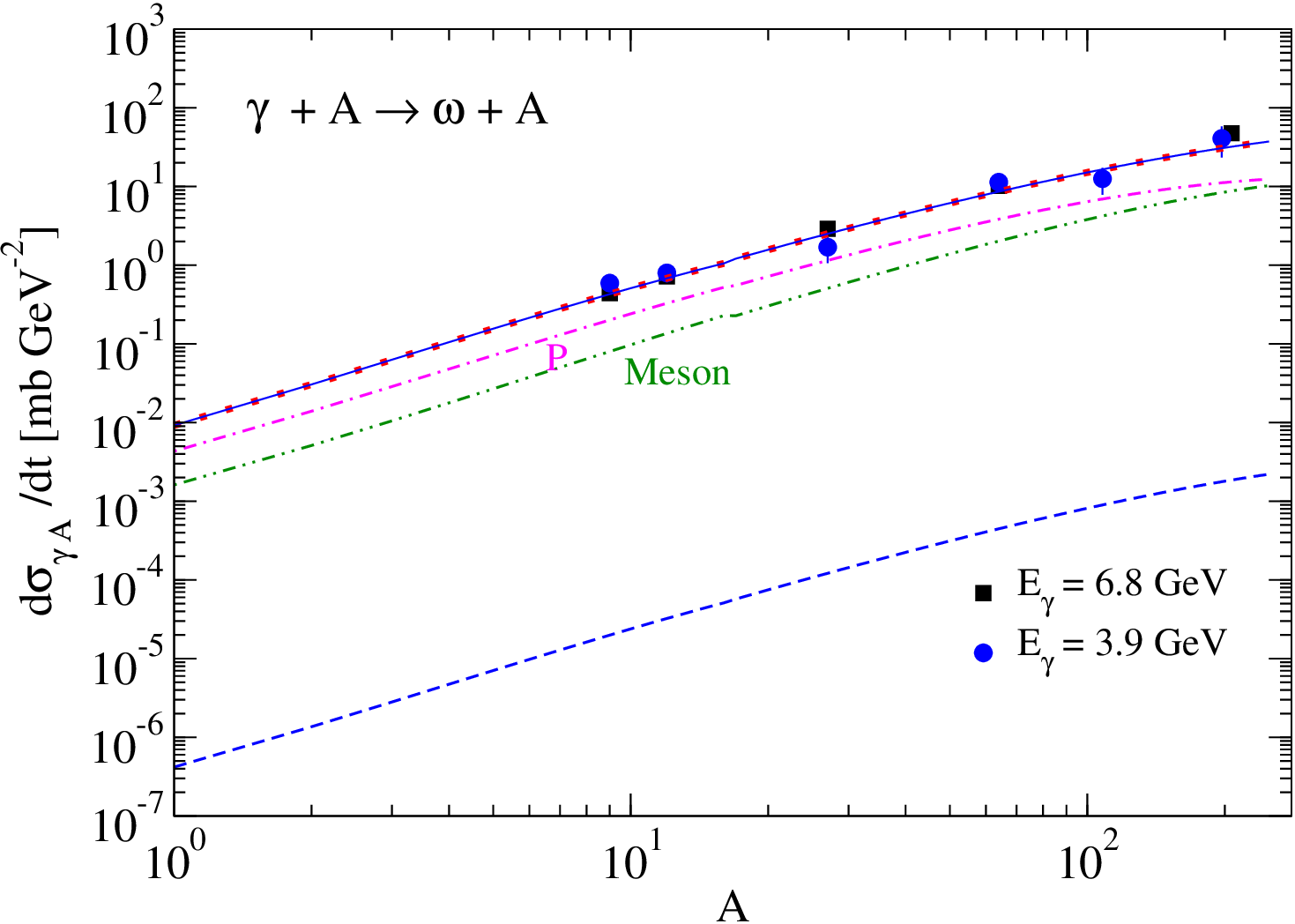}
\caption{ $A$ dependence of the coherent cross section for $\gamma
A\to\omega A$ at $E_\gamma=3.9$ and $6.8$ GeV. The transverse
contribution (dotted) coincides with the full cross section, while
the longitudinal contribution (dashed) is approximately $10^{-4}$
of the transverse one. The Pomeron and combined meson-exchange
contributions are shown. Data are taken from
Refs.~\cite{brodbeck,behrend1}. } \label{fig7}
\end{figure}
\begin{figure}[]
\centering
\includegraphics[width=1\columnwidth,clip]{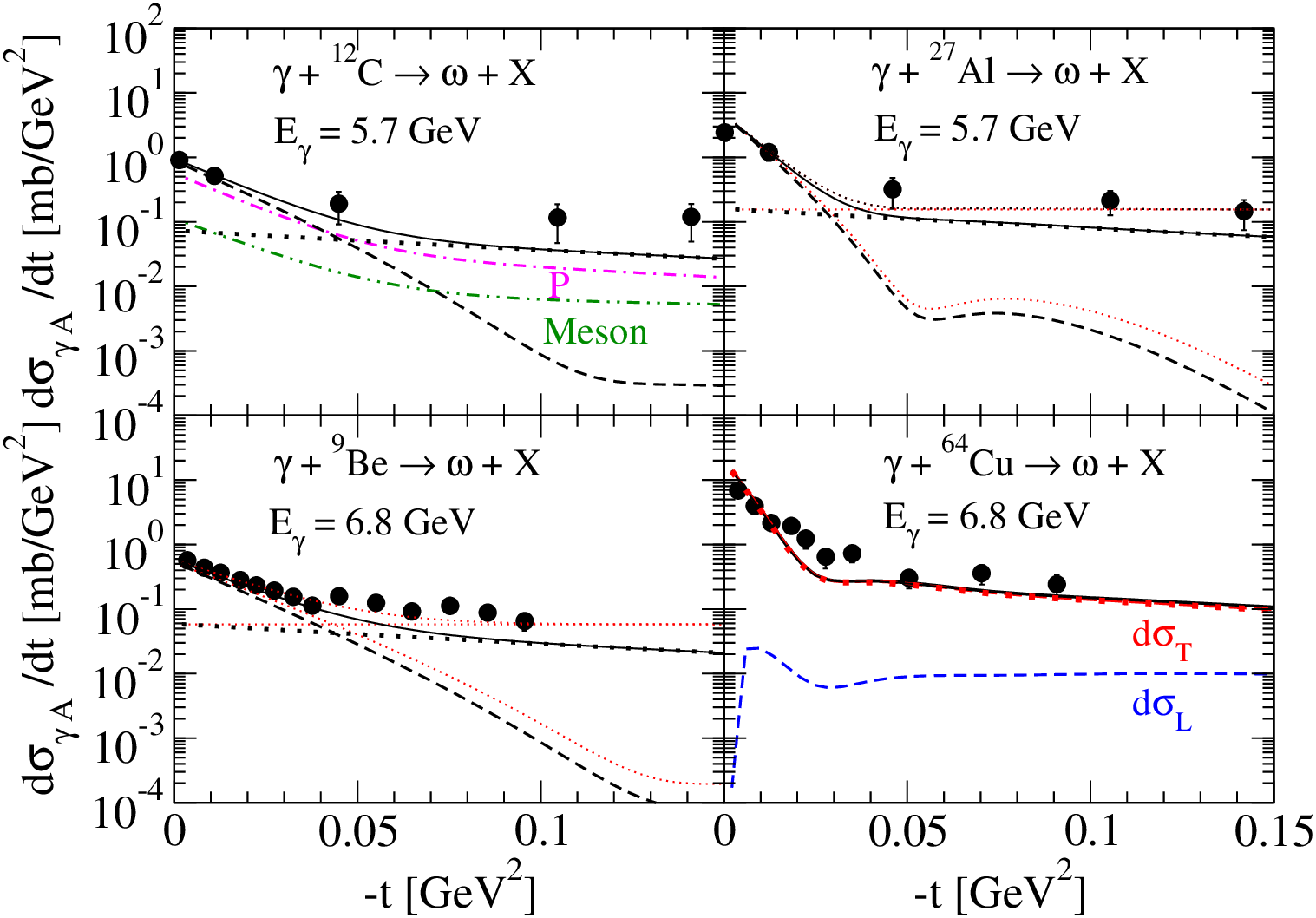}
\caption{ $-t$ dependence of the differential cross sections for
$\gamma A\to\omega X$ on $^{12}$C and $^{27}$Al at $E_\gamma=5.7$
GeV and on $^{9}$Be and $^{64}$Cu at $E_\gamma=6.8$ GeV. The
coherent and incoherent contributions are shown by the dashed and
dotted curves, respectively. For $^{12}$C, the meson-exchange
contribution is approximately $10^{-1}$ of the Pomeron term; for
$^{64}$Cu, the longitudinal contribution is approximately
$10^{-2}$ of the transverse term. The transverse result nearly
coincides with the full cross section. For comparison, the (thin
red) dotted curves for $^{27}$Al and $^{9}$Be targets show the
conventional Glauber--VMD model summarized in
Appendix~\ref{app:conventional}. The Be and Cu data at 6.8 GeV are
taken from Ref.~\cite{behrend}. The C and Al data at 5.7 GeV
\cite{braccini1970} were published without absolute normalization
and are shown as normalized to the calculation of
Ref.~\cite{sibi2002}. } \label{fig8}
\end{figure}
\begin{figure}[]
\centering
\includegraphics[width=0.8\columnwidth,clip]{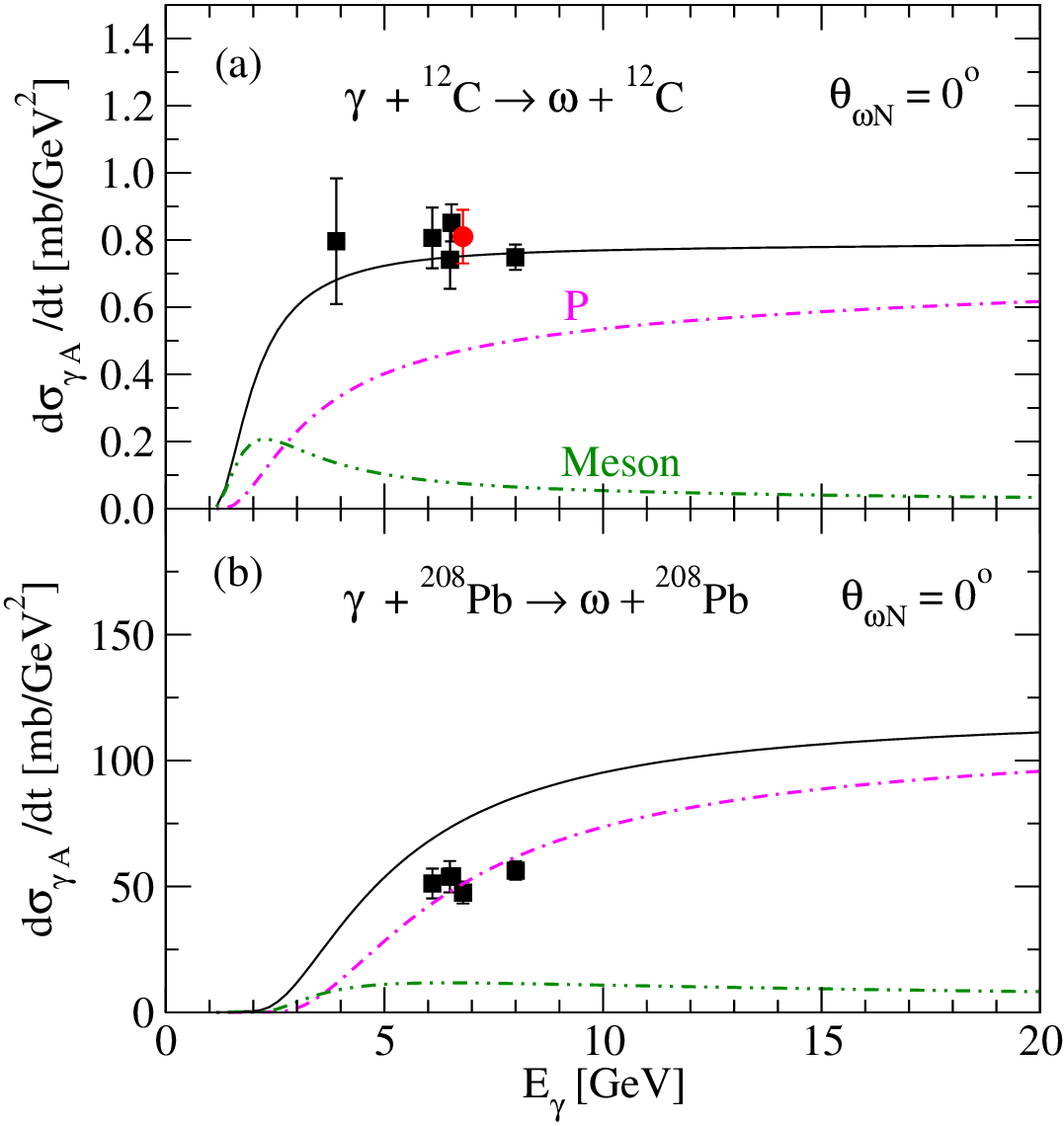}
\caption{ Energy dependence of the coherent cross sections for
$\omega$ photoproduction from $^{12}$C and $^{208}$Pb at
$\theta_{\gamma\omega}^{\rm lab}=0^\circ$. The longitudinal
contribution is of order $10^{-4}$ relative to the transverse
cross section. The coherent cross section for $^{208}$Pb is
approximately two orders of magnitude larger than that for
$^{12}$C. Data are taken from the compilation of
Ref.~\cite{rodrigues2008}. The points from the $\rho^0$
measurements of Refs. \cite{McClellan1971,Alvensleben,
behrend1970} were converted there with the VMD ratio
$f_\omega^2/f_\rho^2=11.8\pm1.3$ of Ref. \cite{behrend}, and the
6.8 GeV carbon point is the analysis in Ref. \cite{rodrigues2008}
of the data of Ref. \cite{behrend}. } \label{fig9}
\end{figure}

Figure~\ref{fig7} shows the mass-number dependence of the coherent
$\omega$-production cross section at $E_\gamma=3.9$ and $6.8$ GeV.
The calculations reproduce the increase of the cross section with
$A$. At both energies, the transverse component is practically
indistinguishable from the full result, whereas the longitudinal
contribution is smaller by approximately four orders of magnitude.
The nuclear attenuation in this figure is obtained from the
polarization-dependent forward $\omega N$ Regge amplitude, rather
than by independently fixing $\sigma_{\omega N}$. Its magnitude is
of the same hadronic scale as that inferred in early nuclear
photoproduction analyses \cite{brodbeck,behrend1}.

The momentum-transfer dependence is presented in
Fig.~\ref{fig8} for carbon and aluminum at
$E_\gamma=5.7$ GeV and for beryllium and copper at
$E_\gamma=6.8$ GeV. The coherent contribution falls rapidly away
from the forward direction, while the incoherent part varies more
slowly and becomes relatively important at larger $-t$. The Pomeron
contribution exceeds the combined meson-exchange contribution in this
energy region. The transverse cross section again accounts for
essentially the full result, whereas the longitudinal part remains
small.

The conventional Glauber--VMD curves shown for two targets in
Fig.~\ref{fig8} provide a qualitative comparison with a different
forward phenomenology. They do not isolate the finite-$t$ production
factor of the present Regge model, because the elementary input and
attenuation prescriptions differ. Such an isolation requires
replacing $f_{\gamma N}^{\lambda}(s,t)$ by
$f_{\gamma N}^{\lambda}(s,t_0)$ at fixed polarization and
fixed nuclear integral, as in Eq.~(\ref{forward-factorized-model}).

Figure~\ref{fig9} gives the energy dependence of coherent $\omega$
production from $^{12}$C and $^{208}$Pb at $\theta_{\gamma\omega}^{\rm lab}=0^\circ$.
The cross section rises rapidly above threshold and
then changes more gradually as Pomeron exchange becomes dominant.
The coherent cross section for the lead target is about two orders
of magnitude larger than that for carbon. In both cases the
longitudinal contribution remains at the level of approximately
$10^{-4}$ relative to the transverse part.

\subsection{$\phi$ photoproduction}

The $\phi$ channel differs from $\rho^0$ and $\omega$ production
through its larger mass and predominantly hidden-strangeness
structure.  The higher threshold reduces the available phase space
and increases the minimum momentum transfer, making coherent
production especially sensitive to the nuclear form factor.  The OZI
rule suppresses nonstrange exchanges, so forward production at several
GeV provides a comparatively clean test of natural-parity Pomeron
exchange \cite{mibe,phi2017}.  GlueX spin-density matrix elements
support natural-parity dominance and small helicity-flip amplitudes in
this regime \cite{gluex-phi2025}.

For the predominantly hidden-strangeness $\phi$, calculations at
normal nuclear density generally predict a smaller mass displacement
than for the nonstrange vector mesons, even when the width is
substantially broadened \cite{klinglphi,leupold}. No in-medium $\phi$
mass shift is included in this subsection.

\begin{figure}[t]
\centering
\includegraphics[width=0.8\columnwidth,clip]{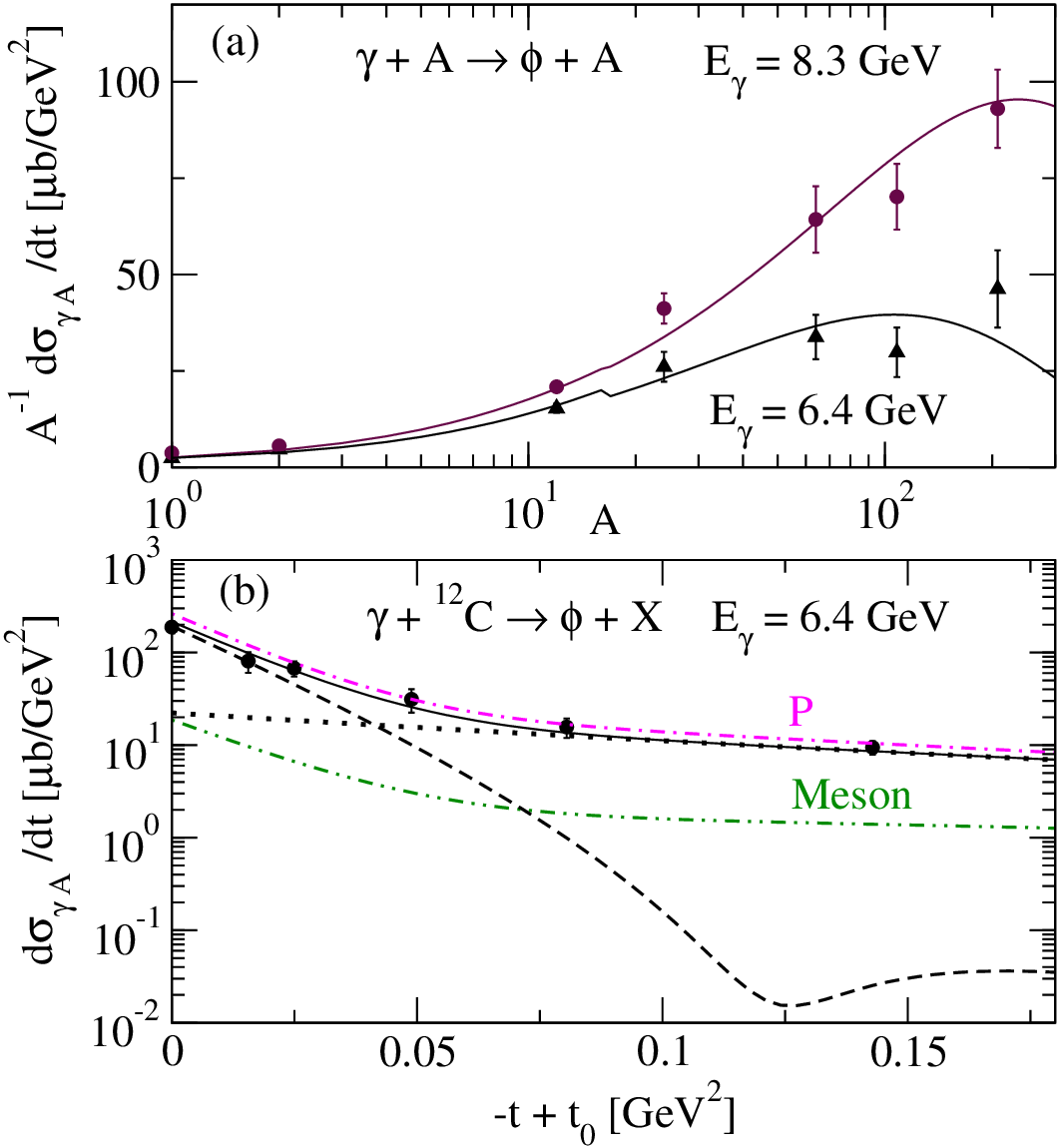}
\caption{ (a) $A$ dependence of the coherent cross section for
$\gamma A\to\phi A$ at $E_\gamma=6.4$ and $8.3$ GeV. (b) $-t$
dependence of the full cross section for $\gamma\,^{12}{\rm
C}\to\phi X$ at $E_\gamma=6.4$ GeV. The coherent and incoherent
contributions are shown separately, together with the Pomeron and
meson-exchange terms. Data are taken from Ref.~\cite{mcc2}. }
\label{fig10}
\end{figure}

Figure~\ref{fig10}(a) shows the mass-number dependence of coherent
$\phi$ production at $E_\gamma=6.4$ and $8.3$ GeV. The increase with
$A$ is reproduced at both energies. Figure~\ref{fig10}(b) presents the
momentum-transfer dependence of the full cross section for
$\gamma\,^{12}{\rm C}\to\phi X$ at $E_\gamma=6.4$ GeV. The coherent
part controls the immediate forward region, while the incoherent
contribution becomes important as $-t$ increases. Pomeron exchange
provides most of the cross section, with a smaller contribution from
the Reggeized meson exchanges.

For comparison, the single-channel optical-model analysis of
Ref.~\cite{sibi2006} compared $\sigma_{\phi N}=10$, 30, and 50 mb
and found that the coherent $A$ dependence at 6.4 and 8.3 GeV is
described with $\sigma_{\phi N}\simeq10$ mb. In the present
calculation, the corresponding attenuation is evaluated from the
Reggeized forward $\phi N$ amplitude through the optical theorem,
which gives a comparable value, $\sigma_{\phi N}\simeq10$ mb, at
these momenta (Fig.~\ref{fig3}).
As in the $\rho^0$ and $\omega$ channels, the carbon cross
section is overwhelmingly transverse.

\section{Nuclear transparency}
\label{sec:transparency}

We next consider the forward incoherent transparencies for
$\gamma A\to VX$. Experimental results are available for the
$\omega$ and $\phi$ channels, and the same framework also gives a
$\rho^0$ prediction. A basic distinction among these channels follows
from the decay length
$l_{\rm dec}=p_V\hbar c/(m_V\Gamma_V)$. The broad $\rho^0$ has a
short proper lifetime, so an appreciable fraction of slowly or
moderately moving mesons can decay to $\pi^+\pi^-$ inside or near the
nucleus. The reconstructed dipion spectrum may then be distorted by
pion final-state interactions. In addition, S\"oding interference
between resonant $\rho^0$ production and nonresonant dipion production
modifies the line shape; this is an amplitude-level production effect,
not itself a final-state interaction
\cite{pdg2024,wu,peters,post,nass,wood1}.

The much narrower $\omega$ and $\phi$ have longer decay paths at the
same momentum, and a larger fraction therefore decays outside the
nucleus. The radiative $\omega\to\pi^0\gamma$ branch, although not the
dominant $\omega$ decay mode, provides a useful photonuclear tag,
whereas $\phi\to K\bar K$ is dominant. Their longer lifetimes reduce,
but do not eliminate, rescattering of the decay products and allow the
measured transparency to follow parent-meson survival more directly
\cite{trnka-elsa,kotulla-elsa,nanova-elsa,ishikawa,wood}.

This kinematical advantage should be distinguished from the in-medium
observable itself. Nuclear transparency primarily constrains the
absorptive $VN$ interaction and hence the collisional width of the
parent meson. A purely real mass shift has little direct effect on a
single-step incoherent survival probability; it is more naturally
probed through coherent phases or reconstructed spectral shapes. The
present calculation therefore follows parent-meson production and
survival but does not simulate the decay stage, and precision
comparisons still require the photon spectrum, acceptance, decay
kinematics, and channel-dependent final-state interactions.

The OZI rule suggests a weaker free-space $\phi N$ interaction than
for the nonstrange vector mesons and hence a comparatively large
$\phi$ transparency. LEPS and CLAS instead reported a stronger
attenuation. From the $A$ dependence of its yield, LEPS extracted
$\sigma_{\phi N}=35^{+17}_{-11}$ mb, much larger than the free-space
value \cite{ishikawa}, and the CLAS dilepton ratios likewise indicate
in-medium widths larger than those obtained in other channels
\cite{wood}. In contrast, the $\phi$ transparency measured with the
ANKE spectrometer in proton--nucleus collisions over
$p_\phi=0.6$--$1.6$ GeV/$c$ corresponds to an effective $\phi N$
absorption cross section of only 14--21 mb, or an in-medium width
about an order of magnitude larger than the free one
\cite{polyanskiy2011,hartmann2012}. Since the Regge amplitude used here
contains no medium effects, it provides a reference against which
these measurements can be compared. We therefore determine the
effective $\phi N$ absorption implied by the photoproduction data
within the present Glauber calculation and compare it both with the
proton-induced value and with the change produced by the two-channel
$\omega$--$\phi$ propagation ansatz introduced below.
Because the larger $\phi$ mass also shortens the coherence length at
fixed photon energy, initial-state shadowing and final-state
propagation are evaluated as separate effects.

The transparency kinematics probe the produced meson at
$p_V\lesssim2$ GeV/$c$; for example, $p_\phi\simeq0.98$ GeV/$c$ at
the LEPS energy $E_\gamma=1.6$ GeV and $p_\omega\simeq0.59$ GeV/$c$ at
the lowest CLAS energy $E_\gamma=1.12$ GeV. In this region, shown in
Fig.~\ref{fig3} for $p_{\rm lab}\gtrsim0.87$ GeV/$c$ and in
Fig.~\ref{fig11}(b) for the lower $\omega$ momenta, the $\sigma(500)$
exchange produces the rapid low-momentum rise of $\sigma_{\rho N}$ and
$\sigma_{\omega N}$, below
the momenta $p_{\rm lab}\gtrsim5$ GeV/$c$ at which the Regge input is
best constrained. The absorptive input of the transparency
calculations therefore carries a larger model uncertainty than that of
the high-energy coherent cross sections in Sec.~III.

In accordance with the numerical calculation, both the nuclear and
elementary cross sections are evaluated at $\theta_{\gamma V}^{\rm
lab}=0$, or equivalently at $t=t_0$; no angular integration is
performed.  The transparency is defined by
\begin{eqnarray}
T_{A,V}^{\rm inc}(s,t_0)
&=&
\left.
\frac{d\sigma_{\gamma A\to VX}^{\rm inc}/dt}
{A\,d\sigma_{\gamma N\to VN}/dt}
\right|_{t=t_0} .
\label{nt-def}
\end{eqnarray}
The data considered below are the $\omega$ measurements from
CBELSA/TAPS, the $\phi$ measurements from SPring-8/LEPS, and the
$\omega$ and $\phi$ measurements from JLab/CLAS
\cite{kotulla-elsa,ishikawa,wood}.

With the polarization dependence of the elementary amplitude kept
explicit, Eq.~(\ref{nt-def}) becomes
\begin{eqnarray}
T_{A,V}^{\rm inc}(s,t_0)
&=&
\left[
A\,\frac{d\sigma_{\gamma N\to VN}}{dt}(s,t_0)
\right]^{-1}
\frac{1}{4}
\sum_{\lambda_\gamma,s_N}
\sum_{\lambda,s_N'}
\nonumber\\
&&\times
\left|
f_{\gamma N}^{\lambda,s_N';\lambda_\gamma,s_N}(s,t_0)
\right|^2
{\cal I}_{A,V}^{\lambda}(s,t_0),
\label{nt-polarized}
\end{eqnarray}
where the common kinematical factor relating
$|f_{\gamma N}|^2$ to $d\sigma_{\gamma N}/dt$ is understood.  The
nuclear integral is
\begin{eqnarray}
{\cal I}_{A,V}^{\lambda}(s,t_0) &=& \int
d^2b\int_{-\infty}^{\infty}dz\, \varrho(b,z)
\nonumber\\
&&\times
P_{V\to V}^{\lambda}(b,z;s)\,
S_{{\rm sh},V}(b,z;s).
\label{nt-nuclear-integral}
\end{eqnarray}
Here $P_{V\to V}^{\lambda}$ is the final-state survival
probability for a meson produced at $(b,z)$ through outgoing
thickness $T_z(b,z)$,
\begin{eqnarray}
P_{V\to V}^{\lambda}(b,z;s)=
\exp\Big[
-\sigma_{VN}^{\lambda}(s)
\int_z^{\infty}dz'\,\varrho(b,z')
\Big], \label{single-channel-survival-limit}
\end{eqnarray}
and $S_{{\rm sh},V}$ is the initial-state photon shadowing factor,
\begin{eqnarray}
S_{{\rm sh},V}(b,z;s)=
\exp\Big[ -\sigma_{VN,{\rm
sh}}(s)
\int_{z-l_{c,V}}^{z}dz'\,\varrho(b,z')\Big]
\label{shadowing-factor-nt} \nonumber\\
\end{eqnarray}
with $l_{c,V}$ from Eq.~(\ref{l_coh}).

In the absence of $\omega$--$\phi$ mixing,
Eq.~(\ref{single-channel-survival-limit}) is the usual single-channel
Glauber survival probability, with $\sigma_{VN}^{\lambda}$ obtained
from the forward Reggeized amplitude through the optical theorem.
Because the transparencies are evaluated at $t=t_0$ and normalized to
the same elementary cross section, the production amplitude
$f_{\gamma N}^{\lambda}$ enters only through the polarization weights,
and $\alpha_{VN}^{\lambda}$ does not appear in the incoherent survival
probability. Without mixing, the comparison with the data therefore
tests the Regge-predicted $\sigma_{VN}^{\lambda}(s)$, a
momentum-dependent prediction of the same amplitude rather than a
fitted constant.
The shadowing strength is set to the transverse Regge cross section,
$\sigma_{VN,{\rm sh}}=\sigma_{VN}^{T}$, evaluated at the produced-meson
energy, as appropriate to the transversely polarized hadronic
component of the real photon; setting it to zero switches shadowing
off. This differs from the fixed effective value used for the
high-energy coherent $\rho^0$ cross section in Sec.~III.A.  The scalar
shadowing factor is applied independently of the final-state
$\omega$--$\phi$ propagator.  The standard interval is $l_{c,V}$; an
enlarged interval is introduced only as a sensitivity test for the CLAS
$\omega$ data.

Since $\int d^3r\,\varrho(r)=A$, one obtains $T_{A,V}^{\rm inc}=1$
when both attenuation mechanisms are switched off.  For
carbon-normalized measurements we use
\begin{eqnarray}
T_{A,V}^{(C)} =\left. \frac{12\,d\sigma_{\gamma A\to VX}/dt}
{A\,d\sigma_{\gamma\,^{12}{\rm C}\to VX}/dt} \right|_{t=t_0},
\label{nt-carbon}
\end{eqnarray}
and the analogous ratio normalized to $^7$Li for the LEPS data.  A
common Woods--Saxon density prescription is adopted for the nuclear
targets in the numerical transparency calculation.

\subsection{In-medium attenuation, shadowing, and two-channel propagation}
\label{subsec:medium-two-channel}

The final-state attenuation is determined from the forward
$VN\to VN$ amplitude at $\theta_{VN}^{*}=0$.
In the low-density limit, the collision broadening and dispersive
mass shift at threshold are
\begin{eqnarray}
\Delta\Gamma_V^{\lambda}(r) &=& \frac{4\pi}{\mu_{VN}}\,
\varrho(r)\,{\rm Im}\,f_{VN}^{\lambda}(s_{\rm th},0),
\label{width-broad}
\\
\Delta m_V^{\lambda}(r) &=& -\frac{2\pi}{\mu_{VN}}\,
\varrho(r)\,{\rm Re}\,f_{VN}^{\lambda}(s_{\rm th},0),
\label{mass-shift}
\end{eqnarray}
where $\mu_{VN}=M_Nm_V/(M_N+m_V)$ and natural units are understood
\cite{friman1,friman2,sibi2002,leupold}. Equations~(\ref{width-broad})
and (\ref{mass-shift}) are quoted for
orientation and are not evaluated numerically. No
density-dependent $\omega$ or $\phi$ mass is inserted into the
transparency curves, and the local-density mass-shift test is confined
to coherent $\rho^0$ production in Sec.~III.A. For a vector meson of momentum $p_V$
propagating through matter of density $\varrho_{\rm sat}$, the collisional
contribution to the width is evaluated as
\begin{eqnarray}
\Delta\Gamma_V^{\lambda}(p_V,\varrho_{\rm sat}) =
\frac{p_V}{E_V}\,\varrho_{\rm sat}\, \sigma_{VN}^{\lambda}(s)\,\hbar c\,,
\label{momentum-width}
\end{eqnarray}
where $E_V=(p_V^2+m_V^2)^{1/2}$ and the cross section is expressed in
${\rm fm}^2$. Equation~(\ref{momentum-width}) gives the collision
width in the nuclear rest frame, $\Delta\Gamma_V=v_V\varrho\sigma_{VN}$,
in which the CBELSA/TAPS and ANKE widths are quoted
\cite{kotulla-elsa,hartmann2012}; the width in the meson rest frame,
which corresponds to the imaginary part of the high-energy relation of
Ref.~\cite{eletsky}, is larger by $\gamma_V=E_V/m_V$. It is evaluated
with the vacuum $m_V$ and $p_V$, consistent with the absence of an explicit
mass shift in the transparency calculations; the corresponding
dispersive effect enters only through $\alpha_{VN}^\lambda$. It gives
the collision broadening shown in Fig.~\ref{fig11}(c), not the
complete in-medium spectral width reconstructed in a specific decay
channel.

\subsubsection{Two-channel $\omega$--$\phi$ propagation}
\label{subsubsec:two-channel}

We examine the survival of a directly produced $\omega$ or $\phi$ in
the two-channel optical model of Appendix~\ref{app:two-channel}.
The vacuum singlet--octet mixing angle is $\theta_{\rm M}=39^\circ$
in our convention \cite{Ambrosino2009,Kimura2018}. For an interaction
diagonal in the nonstrange and strange quark flavors, the rotation is
$\delta=\theta_{\rm M}-\tan^{-1}(1/\sqrt{2})\simeq3.74^\circ$.
This basis follows from the OZI rule in the additive quark model,
and a direct $\omega N\to\phi N$ transition through $\pi$ exchange is
forbidden by $G$ parity. The $39^\circ$ curves in Figs.~\ref{fig12}
and \ref{fig13} illustrate the alternative assumption of a
singlet--octet diagonal interaction, for which no independent
dynamical justification is available.

\subsection{$\omega$ transparency from CBELSA/TAPS}
\label{subsec:omega-transparency}

The CBELSA/TAPS Collaboration measured $\gamma A\to\omega
X\to\pi^0\gamma X$ for $E_\gamma=0.9$--$2.2$ GeV and reported
transparencies normalized to $^{12}$C transparency, $T_A/T_C$
\cite{kotulla-elsa}. The ratios are integrated over the photon energy
range, and the mean $\omega$ momentum of the sample is
$p_\omega\simeq1.1$ GeV/$c$ \cite{kotulla-elsa}, which corresponds to
$E_\gamma\simeq1.4$ GeV for forward production; the calculations of
the CBELSA/TAPS ratios are performed at this energy. The normalization to carbon
removes the elementary nucleon cross
section and reduces common systematic uncertainties.
These data are sensitive to both the final-state $\omega N$
attenuation and the collisional broadening associated with the
forward amplitude. At $E_\gamma=0.9$--$2.2$ GeV, however, the
Regge input lies near the lower end of its intended energy domain,
so the comparison has a larger model uncertainty than the
high-energy coherent results.  Monte Carlo \cite{kaskulov-mcsimul}
and Giessen BUU \cite{muehlich2004,muehlich2006} calculations
provide useful comparisons with the present Regge--Glauber result.

\begin{figure}[]
\centering
\includegraphics[width=0.98\columnwidth,clip]{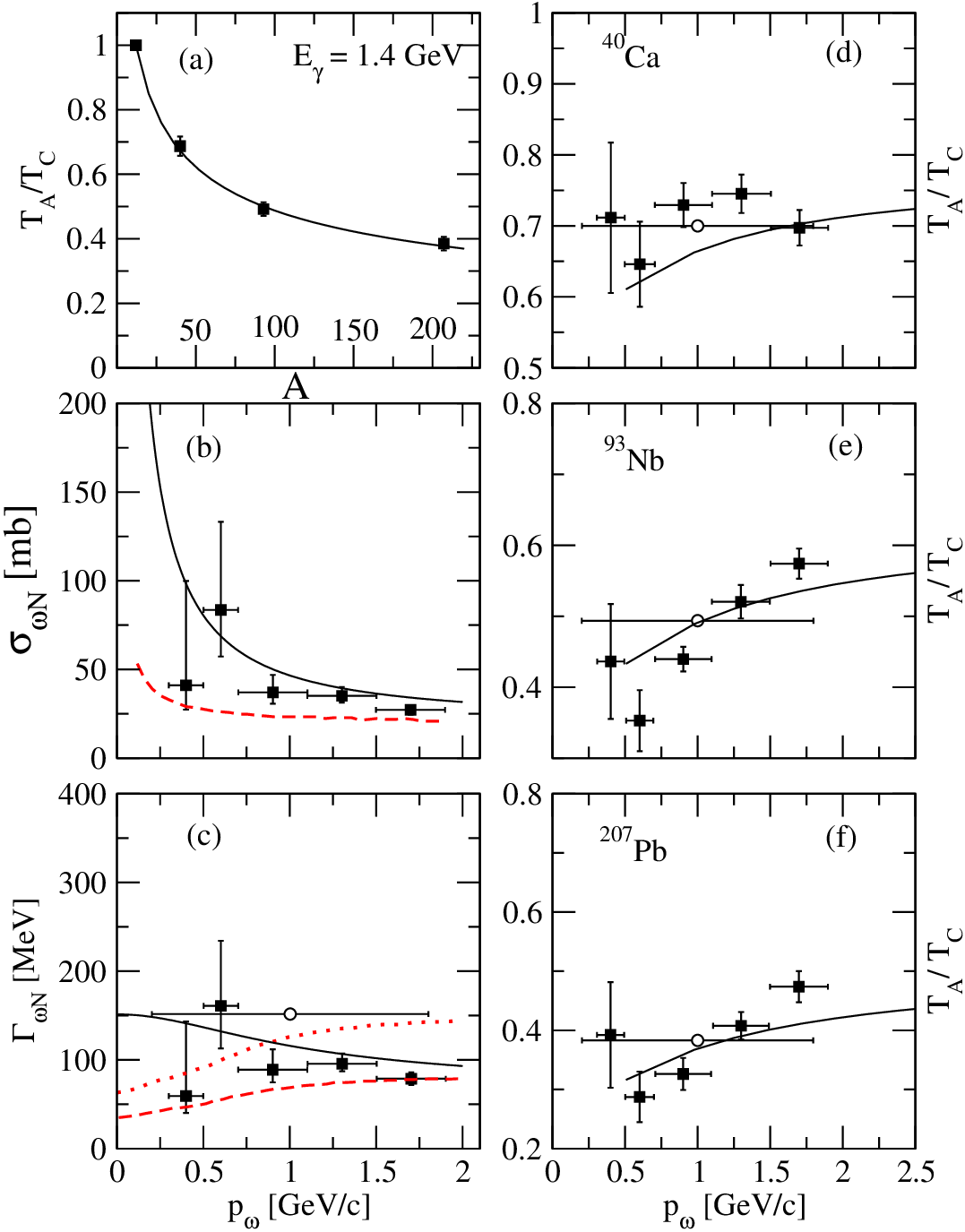}
\caption{ Results for $\gamma A\to\omega X\to\pi^0\gamma X$ at
CBELSA/TAPS.  (a) Carbon-normalized transparency at $E_\gamma=1.4$
GeV, corresponding to the mean momentum $p_\omega\simeq1.1$
GeV/$c$ of the energy-integrated data; the error bars combine the
statistical errors with the 3.5\% systematic uncertainty. (b)
Polarization-averaged total $\omega N$ cross section. (c)
Collisional contribution
$\Delta\Gamma_\omega(p_\omega,\varrho_{\rm sat})$ in the nuclear
rest frame from Eq.~(\ref{momentum-width}). Solid curves are the
present Regge--Glauber results. In panels (b) and (c), the data
and the Giessen BUU results (dashed and dotted curves) are taken
from the 2015 erratum of Ref.~\cite{kotulla-elsa}.  Panels (d),
(e), and (f) show $T_A/T_{^{12}{\rm C}}$ for $^{40}$Ca, $^{93}$Nb,
and $^{207}$Pb, respectively.  Data are from
Ref.~\cite{kotulla-elsa}. } \label{fig11}
\end{figure}

Figure~\ref{fig11}(a) shows that the unmixed, no-shadowing
calculation reproduces the observed decrease with increasing $A$.
Panels (b) and (c) display the polarization-averaged $\omega N$
total cross section and the collisional contribution from
Eq.~(\ref{momentum-width}); the remaining panels show the momentum
dependence for Ca, Nb, and Pb.

\subsection{$\phi$ transparency from SPring-8/LEPS}
\label{subsec:phi-transparency}

\begin{figure}[]
\centering
\includegraphics[width=0.96\columnwidth,clip]{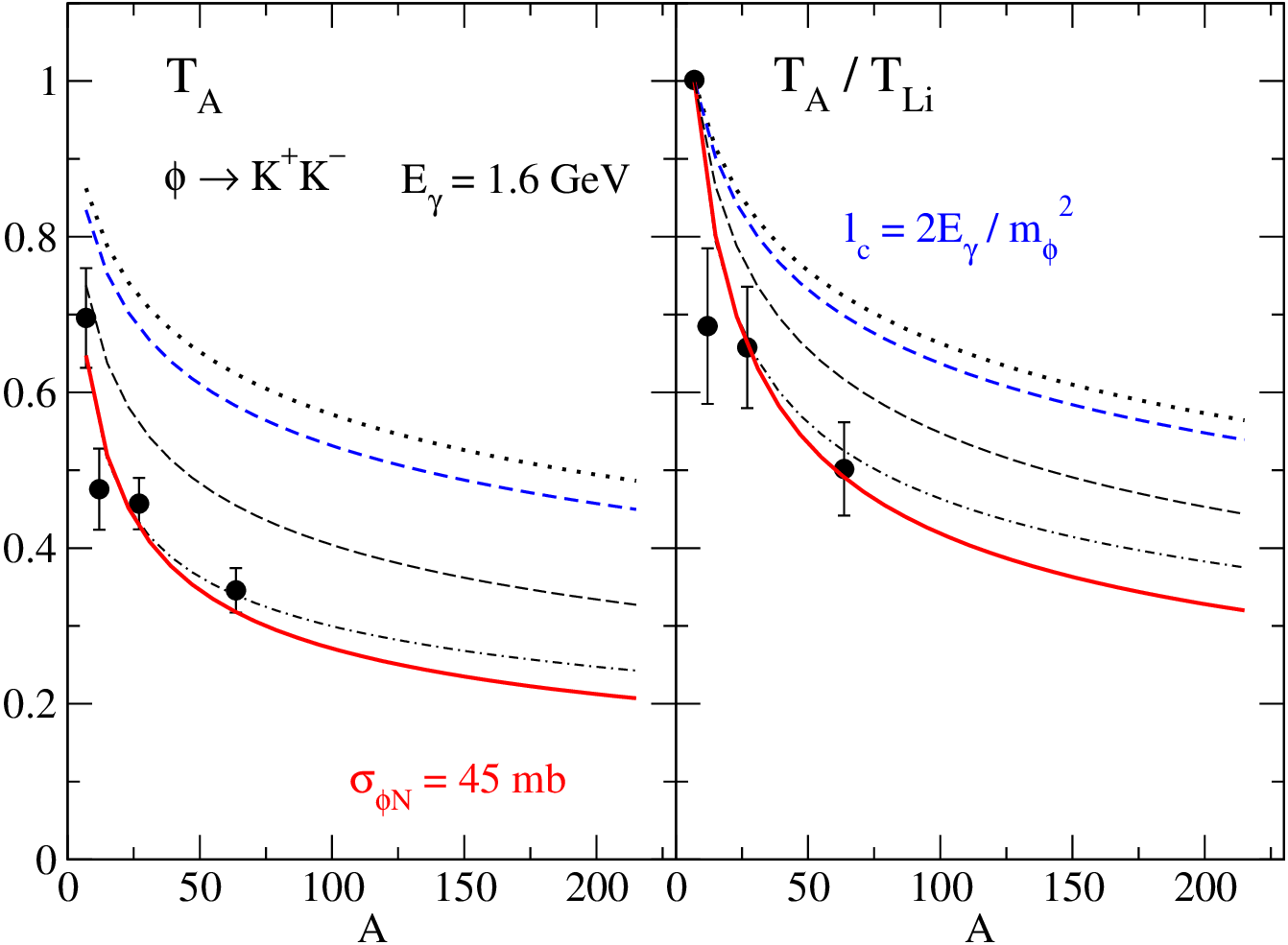}
\caption{ Mass-number dependence of the $\phi$ transparency in
$\gamma A\to\phi X\to K^+K^-X$ at SPring-8/LEPS, evaluated at
$E_\gamma=1.6$ GeV. The left panel is normalized to hydrogen and the
right panel to $^7$Li. Dotted curves: unmixed Regge $\phi N$
interaction without shadowing; dashed curves: the same with shadowing
over the standard coherence length $l_{c,\phi}$; solid curves: unmixed
propagation with the effective $\sigma_{\phi N}=45$ mb implied by the
LEPS data, at unchanged Regge $\alpha_{\phi N}$. The thin dash-dotted and long-dashed curves
illustrate the $2\times2$ $\omega$--$\phi$ opacity with
$\theta_{\rm M}=39^\circ$ without and with the free mass-splitting
phase of Eq.~(\ref{ordered-evolution}), respectively. Data are from
Ref.~\cite{ishikawa}. } \label{fig12}
\end{figure}

The SPring-8/LEPS measurement of $\gamma A\to\phi X\to K^+K^-X$
exhibits a stronger mass-number dependence than obtained from the
relatively weak free-space $\phi N$ interaction of the present model
\cite{ishikawa}. At $E_\gamma=1.6$ GeV, corresponding to
$p_\phi\simeq0.98$ GeV/$c$, the forward Regge amplitude gives
$\sigma_{\phi N}^{T}\simeq13.5$ mb and $\alpha_{\phi N}^{T}\simeq0.26$.
With initial-state shadowing switched off, the calculated Cu/Li ratio
is $0.725$, compared with the LEPS value $0.50\pm0.06$ \cite{ishikawa}.
Increasing $\sigma_{\phi N}$ to 45 mb for all polarizations at fixed
Regge $\alpha_{\phi N}^{\lambda}$ lowers the ratio to $0.493$
(solid curves in Fig.~\ref{fig12}). The hydrogen- and lithium-normalized
yields favor effective cross sections near 42 and 49 mb, respectively,
consistent with the LEPS extraction of $35^{+17}_{-11}$ mb
\cite{ishikawa}.

The comparison with proton-induced production is instructive.
Equation~(\ref{momentum-width}) converts an absorption cross section
into a collisional width at $\varrho_{\rm sat}$. At $p_\phi=0.98$
GeV/$c$, the Regge value $\sigma_{\phi N}^{T}\simeq13.5$ mb gives
$\Delta\Gamma_\phi\simeq30$ MeV, about seven times the free width of
$4.25$ MeV, in agreement with the ANKE result for the same momentum
region \cite{polyanskiy2011,hartmann2012}. The effective value of
$45$ mb would instead correspond to $\Delta\Gamma_\phi\simeq98$ MeV.
The present vacuum amplitude is therefore consistent with the
proton-induced $\phi$ absorption, whereas the LEPS photoproduction data
imply an attenuation about three times stronger. The origin of this
difference is not resolved here. The forward-point calculation does
not include the photon-energy and momentum-transfer averaging of the
LEPS acceptance, $1.5\leq E_\gamma\leq2.4$ GeV and $|t|\leq0.6$
GeV$^2$, nor the final-state interactions of the $K^+K^-$ pair
\cite{ishikawa}. Whether these effects account for the whole
difference cannot be decided from the present data; the CLAS
$e^+e^-$ ratios, which are free of hadronic final-state interactions
of the decay products, are compatible with both values
(Sec.~\ref{subsec:clas-transparency}) \cite{wood}.

The predominantly $s\bar s$ composition of the $\phi$ suppresses its
direct coupling to nonstrange hadrons by the OZI rule. The antikaon in the
$K\bar K$ intermediate state can nevertheless interact with the
nucleus and contribute to the absorptive part of the $\phi$
self-energy~\cite{klinglphi,cabrera2004}. Rescattering of the decay
kaons can separately affect the reconstructed $K^+K^-$ yield.

Formation effects and intrinsic strangeness enter at different stages
of the reaction. A compact color-singlet $s\bar s$ configuration, if
selected in production, interacts weakly until it expands. Its formation
would increase the transparency relative to immediate propagation with
the full $\phi N$ cross section. Electroproduction at varying $Q^2$
and fixed coherence length could test this effect~\cite{Kopeliovich2002}.
Knockout of an intrinsic $s\bar s$ pair in the nucleon can contribute
to the elementary photoproduction amplitude and its polarization
observables~\cite{Titov1998}. A common multiplicative change of the
elementary yield cancels from a normalized transparency. An effect on
its $A$ dependence would require, for example, a change in the relative
weights of polarizations that undergo different attenuation.

At the Cu target the flavor-basis rotation changes the Cu/Li ratio by
less than $0.5\%$. The illustrative $39^\circ$ rotation gives $0.526$
without the free mass phase and $0.618$ when the phase is included.
Standard initial-state shadowing alone lowers the unmixed ratio to $0.700$.

\subsection{$\omega$ and $\phi$ transparencies from JLab/CLAS}
\label{subsec:clas-transparency}

\begin{figure}[]
\centering \hspace{0cm}
\includegraphics[width=0.65\columnwidth,clip]{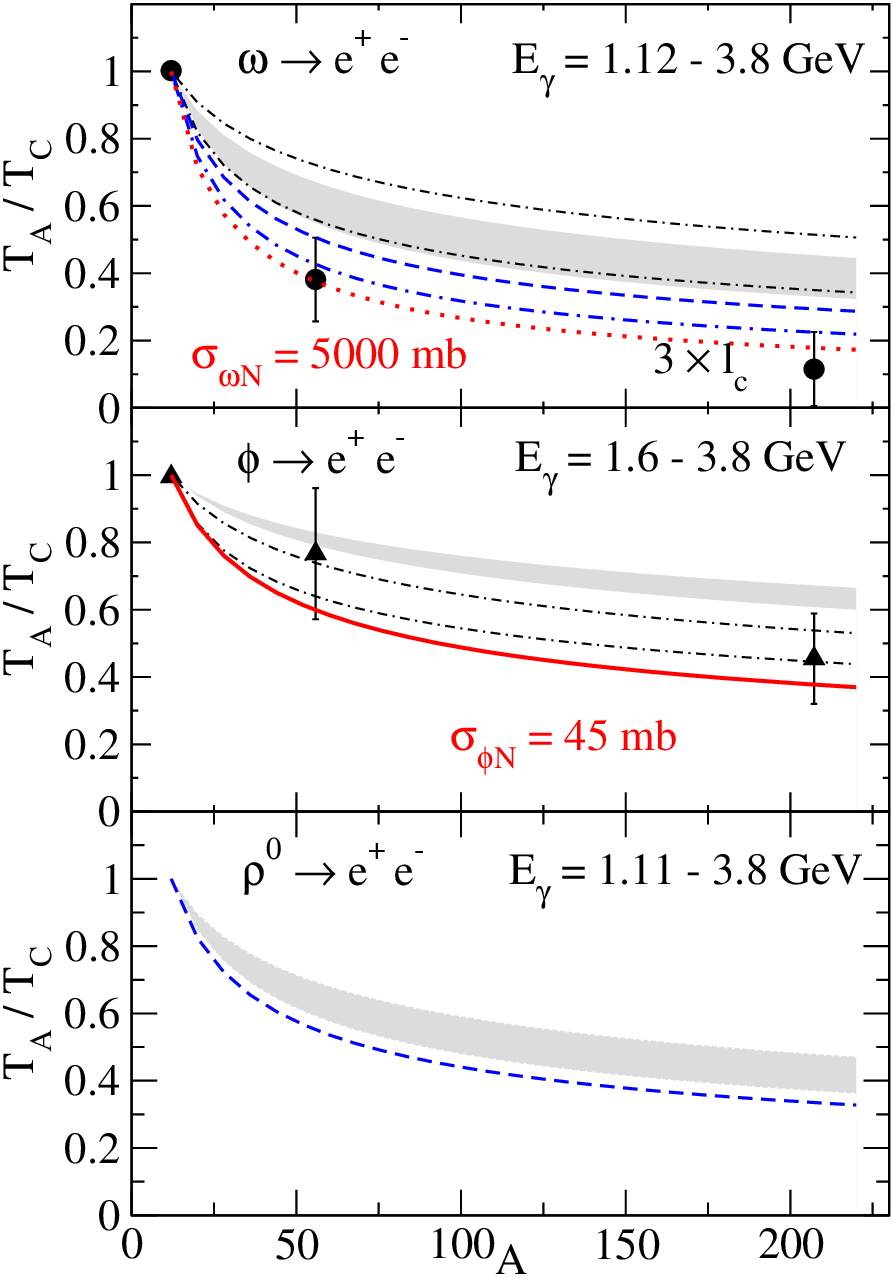}
\caption{ $^{12}$C-normalized nuclear transparencies. The $\omega$
and $\phi$ data are measured in $\gamma A\to VX\to e^+e^-X$ at
JLab/CLAS \cite{wood}; the $\rho^0$ panel is a prediction of the
present calculation. The shaded bands show the unmixed Regge
results over $1.12\leq E_\gamma\leq3.8$ GeV ($\omega$) and
$1.6\leq E_\gamma\leq3.8$ GeV ($\phi$). For the $\omega$, the
dashed and dash-dotted curves include shadowing over
$l_{c,\omega}=2E_\gamma/m_\omega^2$ and $3l_{c,\omega}$ at
$E_\gamma=1.12$ GeV. For the $\phi$, the solid curve uses the
effective $\sigma_{\phi N}=45$ mb determined from the LEPS data.
The thin dash-dotted curves illustrate the thickness-only
$2\times2$ opacity with $\theta_{\rm M}=39^\circ$ at the two ends
of each energy range. The red dotted curve in the $\omega$ panel
is an extreme-absorption reference with $\sigma_{\omega N}=5000$
mb, shown only to illustrate the limited suppression of the
carbon-normalized ratio; for larger $\sigma_{\omega N}$ the ratio
continues to decrease logarithmically. The $\rho^0$ curves span
$1.11\leq E_\gamma\leq3.8$ GeV; the variations from the local mass
shift and standard finite-coherence shadowing are nearly
indistinguishable on this scale. } \label{fig13}
\end{figure}

JLab/CLAS extracted carbon-normalized $\omega$ and $\phi$
transparencies $T_A/T_C$ from the dilepton channel over broad bremsstrahlung
photon-energy intervals \cite{wood}.
To display the channel dependence of nuclear attenuation on the same
footing, we consider the transparency ratio for $\rho^0$ production.
Figure~\ref{fig13} compares the resulting $A$ dependence for the three vector mesons.
The $\omega$ and $\phi$ results are confronted with the corresponding
JLab measurements, whereas the $\rho^0$ panel represents a prediction
of the present Regge--Glauber calculation. In-medium $\rho^0$
photoproduction on nuclei, including the $\rho^0$ transparency ratio,
was studied with an in-medium $\rho$ spectral function in
Refs.~\cite{riek-buu0,riek-buu}.
The displayed energy ranges are not a full average
over the photon flux, angular acceptance, and detector response.
Accordingly, disagreement at the forward point cannot be identified
uniquely with a missing in-medium interaction, and the plotted
comparisons should not be treated as acceptance-folded predictions.
As in Sec.~\ref{subsec:phi-transparency}, the $39^\circ$ mixing
curves are shown only to illustrate the basis sensitivity.

For the $\omega$ channel, the unmixed band remains well above the
data for the heaviest target. The Regge-predicted cross section is
already large at these momenta, $\sigma_{\omega N}^{T}\simeq70$ mb at
$E_\gamma=1.12$ GeV ($p_\omega\simeq0.59$ GeV/$c$) and $45$ mb at
$1.4$ GeV ($p_\omega\simeq1.1$ GeV/$c$), mainly because of the
$\sigma(500)$ exchange; without it,
$\sigma_{\omega N}^{T}\simeq30$ mb at 1.12 GeV. These momenta lie
below the range of Fig.~\ref{fig3} and are shown in Fig.~\ref{fig11}(b).
Since $g_{\gamma\omega\sigma}$ is not well determined, we varied it
consistently in the production and attenuation amplitudes. The
CBELSA/TAPS Ca, Nb, and Pb ratios give $\chi^2=0.5$ for the value
$|g_{\gamma\omega\sigma}|=0.17$ of Table~\ref{tb1} and favor
$|g_{\gamma\omega\sigma}|=0.14$--$0.21$ at $\Delta\chi^2=1$.
The CLAS Fe and Pb ratios, by contrast, would
require $|g_{\gamma\omega\sigma}|\gtrsim0.7$ for an acceptable fit
($\chi^2\lesssim2.3$ for the two points) even at
$E_\gamma=1.12$ GeV, which corresponds to
$\sigma_{\omega N}^{T}\gtrsim200$ mb and gives $\chi^2\simeq46$ for
the three CBELSA/TAPS ratios. The same coupling
would raise the free $\gamma p\to\omega p$ cross section at
$E_\gamma=1.2$ GeV to about 44 $\mu$b, compared with 9.5 $\mu$b for
the value of Table~\ref{tb1}. A larger $\sigma(500)$ coupling
therefore does not resolve the discrepancy.
Increasing a common $\sigma_{\omega N}$ lowers the carbon-normalized
transparency only slowly once production becomes peripheral in both
nuclei. The Regge values of $T_{\rm Pb}/T_{\rm C}$ are $0.377$ at
1.4 GeV and $0.328$ at 1.12 GeV, compared with $0.385\pm0.021$ from
CBELSA/TAPS \cite{kotulla-elsa} and $0.12\pm0.11$ from CLAS
\cite{wood}, respectively. Even $\sigma_{\omega N}=5000$ mb gives
$T_{\rm Pb}/T_{\rm C}\simeq0.18$. With a fixed $\sigma_{\omega N}$,
reaching the CLAS Pb point within one standard deviation requires
$\sigma_{\omega N}\gtrsim550$ mb, whereas the CBELSA/TAPS Pb ratio
deviates by two standard deviations or more for
$\sigma_{\omega N}\gtrsim60$ mb.

 Mixing with $\theta_{\rm M}=39^\circ$ in
Eq.~(\ref{omega-survival}) raises the $\omega$ transparency, because
the weaker $\phi N$-like interaction is admixed into the propagating
state, and therefore moves the prediction further from the data.
Shadowing over the standard coherence length produces only a small
reduction, while the illustrative $3l_{c,\omega}$ interval gives a
moderate additional attenuation; neither removes the discrepancy. The
strong CLAS $\omega$ suppression, which also exceeds the CBELSA/TAPS
absorption \cite{wood}, is thus not reproduced in the present
forward-point optical model. A common fit to the two CLAS and three
CBELSA/TAPS ratios gives $\chi^2_{\rm min}\simeq9.7$ for four degrees
of freedom near $\sigma_{\omega N}\simeq50$ mb, a tension at about
the $2\sigma$ level. A quantitative comparison requires the
experimental flux and acceptance averaging noted above
\cite{das2019}.
For the $\phi$ channel, the unmixed band decreases more slowly with
$A$ than the data, although the large uncertainties leave the Fe point
compatible with it. The effective $\sigma_{\phi N}=45$ mb obtained
from the LEPS comparison, applied without readjustment, gives
$T_{\rm Pb}/T_{\rm C}\simeq0.38$, below the CLAS central value of
$0.46$ but within the quoted uncertainty of $0.13$.
The $39^\circ$ curves also lower the ratio, but for the
reasons given in Sec.~\ref{subsec:phi-transparency} this does not
indicate $\omega$--$\phi$ conversion. Within their larger
uncertainties, the CLAS $\phi$ data are compatible both with the
effective absorption implied by the LEPS data ($\chi^2=1.1$ for the Fe
and Pb points with $\sigma_{\phi N}=45$ mb) and with the unmixed Regge
result ($\chi^2=1.3$ at $E_\gamma=1.6$ GeV). The LEPS and CLAS data thus
do not establish a decay-channel dependence of the inferred
$\phi$ attenuation. Because the dilepton channel is free of hadronic
final-state interactions of the decay products, more
precise dilepton data would provide the cleanest test of the stronger
attenuation suggested by the LEPS data.
The $^{12}$C-normalized $\rho^0$ transparency is predicted to be
close in magnitude to the $\omega$ result and nearly insensitive to
both the local mass shift and standard shadowing. This weak dependence
is consistent with the fact that the real mass phase modifies coherent
interference but does not directly alter the incoherent survival
probability; its only transparency effect arises indirectly through
the finite coherence length. The $\rho^0$ mass shift is therefore not
needed in the transparency analysis.

\subsection{Pattern of the transparency comparisons}
\label{subsec:pattern}

Taken together, the comparisons show a common pattern for the two
channels with measured transparencies. The Regge-predicted
$\sigma_{VN}^{\lambda}(s)$ reproduces the CBELSA/TAPS $\omega$
transparency in the $\pi^0\gamma$ channel and lies close to the lower
end of the $\phi$ absorption measured by ANKE in proton--nucleus collisions with
$K^+K^-$ detection \cite{polyanskiy2011,hartmann2012}. It does not
reproduce the CLAS $\omega$ ratios in the $e^+e^-$ channel or the
LEPS $\phi$ photoproduction ratios, while the CLAS $\phi$ ratios do not
discriminate. A single enlarged effective $\sigma_{VN}$ does not
remove this difference consistently. For the $\omega$, matching the
CLAS Pb ratio within one standard deviation requires
$\sigma_{\omega N}\gtrsim550$ mb, whereas the CBELSA/TAPS Pb ratio
disfavors $\sigma_{\omega N}\gtrsim60$ mb at the $2\sigma$ level. For
the $\phi$, the effective absorption cross section inferred from LEPS
is about three times the ANKE value in the same momentum range.

In the quark-flavor basis the off-diagonal opacity is suppressed by
$\sin\delta\cos\delta\simeq0.065$. The illustrative $39^\circ$
$\omega$--$\phi$ rotation lowers the calculated $\phi$ transparency
but raises the $\omega$ transparency, worsening agreement with CLAS.
Cabrera {\it et al.}~\cite{Cabrera2017} find that the in-medium
$K\bar K$ cloud accounts for part of the $\phi$ attenuation and that
including resonant $\phi N$ scattering brings the calculated
transparency closer to the LEPS data. The origin of the full
attenuation represented by our effective $\sigma_{\phi N}\simeq45$ mb
remains open.

CLAS extracted the $\omega$ yield in a finite $e^+e^-$ mass interval
after subtracting the broad $\rho^0$ contribution \cite{wood}.
As pointed out in Ref.~\cite{wood}, interference between the $\rho^0$ and $\omega$
dilepton amplitudes can affect the yield assigned to the $\omega$ peak,
whereas the corresponding $\rho^0$ contribution to the $\pi^0\gamma$
channel is small \cite{das2016}. Establishing whether this interference contributes to
the low Pb/C ratio requires a calculation of the dilepton mass spectra
for both targets folded with the CLAS acceptance.

\section{Summary and conclusions}
\label{sec:summary}

We have developed a polarization-dependent Glauber description of
coherent and incoherent $\rho^0$, $\omega$, and $\phi$
photoproduction from nuclei. The Reggeized
$f_{\gamma N}^{\lambda}(s,t)$ amplitude is evaluated at the external
momentum transfer, while the forward $f_{VN}^{\lambda}(s,0)$ amplitude
determines $\alpha_{VN}^{\lambda}$ and
$\sigma_{VN}^{\lambda}$ through the optical theorem. The production
mechanism and attenuation are thus connected without replacing the
elementary reaction by a scalar forward VMD relation.
The principal finding is that, with a common set of Regge inputs,
the forward Regge--Glauber description does not account for all of
the measured nuclear transparencies: the LEPS $\phi$ and
CLAS $\omega$ data call for stronger attenuation, which the
$\omega$--$\phi$ mixing considered here does not provide.

Within the laboratory-frame eikonal domain, the calculation reproduces
the principal mass-number, momentum-transfer, and energy dependences.
A direct numerical test of the longitudinal phase shows a change of
about 0.5--1.2\% in the high-energy Au integrated coherent cross
section, but up to about 11\% for carbon at $W=3$ GeV.
This quantifies the stated static nuclear-phase approximation
without claiming exact coherent nuclear recoil.
The $\sigma(500)$ exchange is important near threshold in the
$\rho^0$ and $\omega$ channels, whereas Pomeron exchange dominates at
higher energies, and forward real-photon production is almost entirely
transverse. The dispersive in-medium effect implied by
${\rm Re}\,f_{\rho N}$ is already contained in the Glauber phase. An
additional energy-independent $\rho^0$ mass reduction of the
Brown--Rho type, introduced as a real eikonal phase with the vacuum
couplings and absorptive amplitude unchanged, steepens the
mass-number dependence of the coherent strength and degrades the
comparison, with or without initial-state shadowing.
Its effects on the momentum-transfer and
high-energy dependences are negligible, while finite-coherence
shadowing improves the high-energy coherent $\rho^0$ cross section
\cite{star1,star2,star3,alice}.

For nuclear transparency, the Regge-predicted $\sigma_{VN}^{\lambda}(s)$
reproduces the CBELSA/TAPS $\omega$ attenuation
\cite{kotulla-elsa}. For the $\phi$ it gives
$\sigma_{\phi N}^{T}\simeq13.5$ mb at $E_\gamma=1.6$ GeV, corresponding to
a collisional width of about seven times the free $\phi$ width at
saturation density, close to the lower end of the $\phi$ absorption
measured in proton--nucleus collisions
\cite{polyanskiy2011,hartmann2012}. The SPring-8/LEPS photoproduction
data instead favor an effective $\sigma_{\phi N}$ of about 40--50 mb,
consistent with the LEPS extraction \cite{ishikawa}. The CLAS $\phi$
dilepton ratios admit both the LEPS effective cross section and the
Regge value \cite{wood}. For the CLAS $\omega$ ratios,
reaching the Pb point within
one standard deviation requires $\sigma_{\omega N}\gtrsim550$ mb,
whereas the CBELSA/TAPS Pb ratio disfavors
$\sigma_{\omega N}\gtrsim60$ mb at the $2\sigma$ level.
The $3.74^\circ$ rotation in the
quark-flavor basis has little effect. In the singlet/octet basis the
mass-splitting phase reduces the additional $\phi$ attenuation from
the $39^\circ$ rotation by about one half, and the same rotation moves
the CLAS $\omega$ result farther from the data. Standard finite-coherence
shadowing supplies only a small
additional reduction. The predicted carbon-normalized $\rho^0$
transparency is similar in scale to the $\omega$ result and is nearly
unchanged by the mass shift or standard shadowing, because a real
propagation phase modifies coherent interference but not the
single-step incoherent survival probability.

The transparency calculation follows production and propagation of
the parent meson; photon-flux and acceptance averaging and
channel-dependent interactions of the decay products remain outside
its scope. The omitted $\pi$ exchange changes the absolute
incoherent $\omega$ cross sections but leaves the transparency
ratios unchanged, whereas the low-energy uncertainty of the forward
Regge amplitude limits direct extractions of effective $VN$
absorption strengths; the effective $\sigma_{\phi N}$ quoted above
is subject to the same caveat. Within these limitations,
polarization-resolved Regge
amplitudes, shadowing, and nuclear attenuation are described
consistently in one Glauber framework. Extension to electroproduction
requires the corresponding virtual-photon form factors and
longitudinal amplitudes and is relevant to future Jefferson Lab and
Electron-Ion Collider studies \cite{acca,lomn,ali}. Nuclear
transparencies in $\pi^+$, $K^+$, and $\rho^0$ electroproduction have
been analyzed in a related Glauber framework
\cite{btk2024,btk2025,btk2026}.

       \section*{ACKNOWLEDGMENT}

This work was supported by National Research Foundation of Korea Grant
No. NRF-2022R1A2B5B01002307 and by the Institute for Basic Science
(IBS-R031-D1).

       \section*{DATA AVAILABILITY}

The data supporting the findings of this study are available within the
article and from the references cited therein.

\appendix

\section{Conventional polarization-averaged Glauber--VMD formulation}
\label{app:conventional}

For comparison, we summarize the conventional polarization-averaged
Glauber--VMD formulation. Vector-meson dominance then relates the
forward elementary photoproduction cross section to
$\alpha_{VN}$ and $\sigma_{VN}$ as
\cite{bauer,sibi2002,sibi2006,chudakov}
\begin{eqnarray}
\left. \frac{d\sigma_{\gamma N}}{dt} \right|_{t=0} &=&
\frac{1}{16\pi} \frac{e^2}{f_V^2} \frac{q^{*2}}{k^{*2}} \left[
1+\alpha_{VN}^2(s) \right] \sigma_{VN}^2(s).\qquad
\label{vmd-relation}
\end{eqnarray}
Thus, the detailed $\gamma N\to VN$ production mechanism is
replaced by its forward VMD representation.

Neglecting explicit spin and polarization dependences, the sum of
the coherent and incoherent nuclear differential cross sections
takes the factorized form \cite{bauer,sibi2002,sibi2006,chudakov}
\begin{eqnarray}
\frac{d\sigma_{\gamma A}}{dt} &=& \left. \frac{d\sigma_{\gamma
N}}{dt} \right|_{t=0} \Bigg\{ \left| \int d^3r\,
\varrho(\boldsymbol r) e^{i\boldsymbol{\Delta}\cdot\boldsymbol r}
\right.
\nonumber\\
&&\left. \times \exp\left[ -\frac{1}{2}
\left(1-i\alpha_{VN}\right) \sigma_{VN}T_z(b,z) \right] \right|^2
\nonumber\\
&&+ \int d^3r\, \varrho(\boldsymbol r) \exp\left[
-\sigma_{VN}T_z(b,z) \right] \Bigg\}, \label{conv-glauber}
\end{eqnarray}
where the nuclear thickness and the momentum transfer squared are
$T_z(b,z) = \int_z^\infty dz'\,\varrho(b,z')$ and $\Delta_l \simeq
\frac{m_V^2}{2k_0}, \Delta_t^2 \simeq 4|\boldsymbol
k|\,|\boldsymbol q| \sin^2\frac{\theta_{\gamma V}^{\rm lab}}{2}$
in the limit $M_A\gg k_0\gg m_V$ with the normalization $\int
d^3r\,\varrho(\boldsymbol r)=A$. The first and second terms in
braces are the coherent and incoherent contributions,
respectively. Equation~(\ref{conv-glauber}) contains a common
scalar attenuation factor and therefore does not separate
transverse and longitudinal vector-meson production.

Because direct $VN$ scattering data are unavailable for unstable
vector mesons, the polarization-averaged forward amplitude is
usually extracted from photonuclear reactions or represented by a
Regge-type power parameterization.
The forward $\omega N$ amplitude adopted in Ref.~\cite{sibi2002}, for
instance, is
\begin{eqnarray}
&& f_{\omega N}(s,0) = \frac{q^*}{4\pi\hbar c} \Bigg[ 0.173
\left(\frac{s}{s_0}\right)^\epsilon - 2.726
\left(\frac{s}{s_0}\right)^{-\eta}
\nonumber\\
&&\hspace{0.51cm} +i \left\{ 1.359
\left(\frac{s}{s_0}\right)^\epsilon + 3.164
\left(\frac{s}{s_0}\right)^{-\eta} \right\} \Bigg]\ {\rm fm},
\label{sibi}
\end{eqnarray}
where $\epsilon=0.08$ and $\eta=0.45$. The rising $s^\epsilon$
term represents the Pomeron contribution, whereas the falling
$s^{-\eta}$ term represents the secondary Regge contribution
\cite{donn1992}.

The distinction from the present formulation is that
Eq.~(\ref{conv-glauber}) uses the forward, polarization-averaged
VMD factor in Eq.~(\ref{vmd-relation}). Here, instead, $f_{\gamma
N}^{\lambda}(s,t)$ is evaluated at the actual external momentum
transfer, while $\alpha_{VN}^{\lambda}$ and
$\sigma_{VN}^{\lambda}$ are calculated from the same
polarization-dependent Reggeized forward $VN$ amplitude. The
energy, momentum-transfer, exchange, and helicity dependences of
the elementary reaction therefore remain explicit in both the
coherent and incoherent nuclear cross sections. The thin red dotted
curves in Fig.~\ref{fig8} compare the present results with
Eq.~(\ref{conv-glauber}); as noted in Sec.~III.B, this comparison
involves different elementary inputs and attenuation prescriptions and
does not isolate the finite-$t$ production factor.

\section{Determination of the beam-axis eikonal domain}
\label{app:eikonal-domain}

The Reggeized elementary amplitude can be evaluated at finite momentum
transfer, but the nuclear calculation approximates the actual meson
trajectory by a path parallel to the photon axis. For a meson produced
at $\boldsymbol{r}=(\boldsymbol{b},z)$, the straight-line thickness
along its physical propagation direction is
\begin{eqnarray}
T_{\widehat q}(\boldsymbol{r}) &=& \int_0^\infty d\ell\,
\varrho\left(\boldsymbol{r}+\ell\widehat{\boldsymbol{q}}\right),
\qquad \widehat{\boldsymbol{q}}=
\frac{\boldsymbol{q}}{|\boldsymbol{q}|}. \label{tilted-thickness}
\end{eqnarray}
The beam-axis implementation instead uses
\begin{eqnarray}
T_z(b,z) &=& \int_0^\infty d\ell\,\varrho(b,z+\ell) \nonumber\\
&=&\int_z^\infty dz'\,\varrho(b,z'). \label{thickness}
\end{eqnarray}

The range over which $T_{\widehat q}$ may be replaced by $T_z$ is
determined numerically from the density-weighted relative path
correction
\begin{eqnarray}
\delta_{\rm path}(\theta;A) &=& \Big[\int
d^3r\,\varrho_A(r) \left\langle\left|T_{\widehat
q}(\boldsymbol{r})
-T_z(\boldsymbol{r})\right|\right\rangle_{\phi_b}\Big]
\nonumber\\
&&\times\Big[\int d^3r\,\varrho_A(r)T_z(\boldsymbol{r})\Big]^{-1}.
\label{path-correction}
\end{eqnarray}
Here $\langle\cdots\rangle_{\phi_b}$ denotes the average over the
azimuthal orientation of the production plane relative to the impact
parameter. The limiting angle is the largest acute laboratory angle
that satisfies
\begin{eqnarray}
\delta_{\rm path}(\theta_{\rm eik}^{\rm lab};A)
&\leq&\delta_{\rm tol}.
\label{path-tolerance}
\end{eqnarray}
Thus $\sin\theta_{\rm eik}^{\rm lab}$ is an accuracy criterion for the
beam-axis trajectory and not a dynamical parameter of the Regge model.

Since the incident photon has no transverse momentum in the nuclear
laboratory frame,
\begin{eqnarray}
\Delta_t &=& |\boldsymbol{q}|\sin\theta_{\gamma N}^{\rm lab}.
\label{transverse-transfer}
\end{eqnarray}
Combining this relation with Eq.~(\ref{eikonal-parameter}) fixes the
lower momentum-transfer boundary through
\begin{eqnarray}
\frac{\Delta_t(t_{\rm eik};E_\gamma)}
{|\boldsymbol{q}(t_{\rm eik};E_\gamma)|}
&=&\sin\theta_{\rm eik}^{\rm lab}(A).
\label{eikonal-lower-bound}
\end{eqnarray}
The numerical calculations use $\delta_{\rm tol}=0.05$. The resulting
angles quoted in Sec.~II.C are the maximum values admitted by this
five-percent criterion. The five-percent tolerance
bounds an integrated nuclear-thickness diagnostic, not the relative
error of every differential or integrated cross section.

\section{Local-density mass-shift phase for coherent $\rho^0$
production}
\label{app:rho-mass-phase}

For a $\rho^0$ produced at $(\boldsymbol b,z)$, the local in-medium
momentum at fixed energy is
\begin{eqnarray}
p_\rho^*(b,z') &=&
\sqrt{E_\rho^2-m_\rho^{*2}(b,z')}.
\label{rho-local-momentum}
\end{eqnarray}
In the straight-line WKB approximation, the phase accumulated along
the outgoing path relative to vacuum propagation is
\begin{eqnarray}
\chi_m(b,z) &=& \frac{1}{\hbar c}\int_z^\infty dz'\,
\left[p_\rho^*(b,z')-p_\rho\right]. \label{rho-mass-phase-def}
\end{eqnarray}
For $p_\rho\gg m_\rho$, the momentum difference is
\begin{eqnarray}
p_\rho^*(b,z')-p_\rho &\simeq&
\frac{m_\rho^2-m_\rho^{*2}(b,z')}{2p_\rho}.
\label{rho-mass-high-energy}
\end{eqnarray}
Substitution of Eq.~(\ref{rho-local-mass}) gives
\begin{eqnarray}
\chi_m(b,z)=
\frac{m_\rho^2}{2p_\rho\hbar c}
\Big[\frac{2C_\rho}{\varrho_{\rm sat}}T_1(b,z)
-\frac{C_\rho^2}{\varrho_{\rm sat}^2}T_2(b,z)\Big],
\label{rho-mass-phase-explicit}
\end{eqnarray}
where
\begin{eqnarray}
T_1(b,z)&=&\int_z^\infty dz'\,\varrho_A(b,z')=T_z(b,z),
\nonumber\\
T_2(b,z)&=&\int_z^\infty dz'\,\varrho_A^2(b,z').
\label{rho-density-thicknesses}
\end{eqnarray}
The phase is purely real and therefore changes the coherent
interference among production points but does not alter the
incoherent attenuation probability. Accordingly, the incoherent
factor remains $\exp[-\sigma_{\rho N}^\lambda T_z(b,z)]$.

When initial-state photon shadowing is included, the coherence length
is evaluated with the production-weighted density
\begin{eqnarray}
\overline{\varrho}_{\rm prod} &=& \frac{\int d^3r\,\varrho_A^2(r)}{\int
d^3r\,\varrho_A(r)},
\nonumber\\
m_{\rho,{\rm eff}}^* &=&m_\rho\left[1-C_\rho
\frac{\overline{\varrho}_{\rm prod}}{\varrho_{\rm sat}}\right],
\nonumber\\
l_{c,\rho}^* &=& \frac{2E_\gamma}{m_{\rho,{\rm eff}}^{*2}}.
\label{rho-mass-shadow-length}
\end{eqnarray}
This averaged mass enters only the finite-coherence shadowing
length; the outgoing coherent phase in
Eq.~(\ref{rho-mass-phase-explicit}) retains the local-density
dependence.

\section{Two-channel $\omega$--$\phi$ optical propagation}
\label{app:two-channel}

Motivated by the coupled-channel analysis of
Sibirtsev {\it et al.}~\cite{sibi2006}, we propagate a meson of
polarization $\lambda$ in the physical $(\omega,\phi)$ basis. The
optical matrix is
\begin{equation}
\begin{aligned}
\widehat\Sigma^\lambda &=
R(\beta)\,{\rm diag}(\Sigma_a^\lambda,\Sigma_b^\lambda)\,R^T(\beta),\\
\Sigma_j^\lambda&=\sigma_{jN}^\lambda(1-i\alpha_{jN}^\lambda),\\
R(\beta)&=\begin{pmatrix}
\cos\beta & \sin\beta\\ -\sin\beta & \cos\beta
\end{pmatrix}.
\end{aligned}
\label{eq:omega-phi-opacity}
\end{equation}
The eigenvalues are approximated by the $\omega N$- and $\phi N$-like
forward Regge interactions, respectively. The off-diagonal element
is $(\Sigma_b^\lambda-\Sigma_a^\lambda)\sin\beta\cos\beta$.
We use $\beta=\delta$ for the quark-flavor basis and $\beta=\theta_M$
for the illustrative singlet--octet assignment.

For a meson $V$ produced at $(b,z)$ with $\psi^\lambda(z)=e_V$,
where $e_\omega=(1,0)^T$ and $e_\phi=(0,1)^T$, the propagation and
survival probability entering Eq.~(\ref{nt-nuclear-integral}) are
\begin{equation}
\begin{aligned}
\frac{d\psi^\lambda}{dz'}&=
\left[-\tfrac12\varrho(b,z')\widehat\Sigma^\lambda
 +i\,{\rm diag}(\Delta q,0)\right]\psi^\lambda,\\
\Delta q&=\frac{m_\phi^2-m_\omega^2}{2p_\phi\hbar c},\\
P^\lambda_{V\to V}&=
\left|e_V^T\psi^\lambda(z_{\rm out})\right|^2 .
\end{aligned}
\label{ordered-evolution}
\end{equation}
Here $z_{\rm out}$ lies beyond the nuclear density. For the $\phi$
curves at $E_\gamma=1.6$ GeV, $\Delta q\simeq1.1~{\rm fm}^{-1}$.
With $\Delta q=0$, write
$S_j^\lambda=\exp[-\Sigma_j^\lambda T_z(b,z)/2]$, where
$T_z(b,z)=\int_z^\infty\varrho(b,z')\,dz'$. Then
\begin{equation}
\begin{aligned}
P_{\omega\to\omega}^\lambda&=
 \left|\cos^2\!\beta\,S_a^\lambda+\sin^2\!\beta\,S_b^\lambda\right|^2,\\
P_{\phi\to\phi}^\lambda&=
 \left|\sin^2\!\beta\,S_a^\lambda+\cos^2\!\beta\,S_b^\lambda\right|^2 .
\end{aligned}
\label{omega-survival}
\end{equation}


\begin{thebibliography}{99}

\bibitem{acca} A. Accardi {\it et\ al.}, Eur. Phys. J. A {\bf 52}, 268 (2016).

\bibitem{lomn} M. Lomnitz and S. R. Klein, Phys. Rev. C {\bf 99}, 015203 (2019).

\bibitem{ali} A. Ali {\it et\ al.}, Jefferson Lab Proposal No. PR12-18-001.

\bibitem{kolbig} K. S. K$\ddot{o}$lbig and B. Margolis, Nucl. Phys. B {\bf 6}, 85 (1968).

\bibitem{margolis} B. Margolis, Acta Phys. Pol. B {\bf 2}, 57 (1971).

\bibitem{bauer} T. H. Bauer, R. D. Spital, D. R. Yennie, and F. M. Pipkin,
Rev. Mod. Phys. {\bf 50}, 261 (1978); {\bf 51}, 407(E) (1979).

\bibitem{yennie} D. R. Yennie, in {\it Hadronic Interactions of
Electrons and Photons}, edited by J. Cumming and H. Osborn
(Academic Press, London, 1971), p. 321.

\bibitem{peters} W. Peters, M. Post, H. Lenske, S. Leupold, and U. Mosel,
Nucl. Phys. A {\bf 632}, 109 (1998).

\bibitem{post} M. Post, S. Leupold, and U. Mosel, Nucl. Phys. A {\bf 741}, 81 (2004).

\bibitem{wood1} M. H. Wood {\it et\ al.}, Phys. Rev. C {\bf 78}, 015201 (2008).

\bibitem{kotulla-elsa} M. Kotulla {\it et\ al.}, Phys. Rev. Lett.
{\bf 100}, 192302 (2008); {\bf 114}, 199903 (2015).

\bibitem{nanova-elsa} M. Nanova {\it et\ al.}, Phys. Rev. C {\bf 82}, 035209 (2010).

\bibitem{ishikawa} T. Ishikawa {\it et\ al.}, Phys. Lett. B {\bf 608}, 215 (2005).

\bibitem{wood} M. H. Wood {\it et\ al.}, Phys. Rev. Lett. {\bf 105}, 112301 (2010).

\bibitem{leupold} S. Leupold, V. Metag, and U. Mosel,
Int. J. Mod. Phys. E {\bf 19}, 147 (2010).

\bibitem{sibi2002} A. Sibirtsev, Ch. Elster, and J. Speth, arXiv:nucl-th/0203044 (2002).

\bibitem{sibi2006} A. Sibirtsev, H.-W. Hammer, U.-G. Mei{\ss}ner,
and A. W. Thomas, Eur. Phys. J. A {\bf 29}, 209 (2006).

\bibitem{chudakov} E. Chudakov, S. Gevorkyan, and A. Somov, Phys. Rev. C {\bf 93}, 015203 (2016).

\bibitem{omega2019} B.-G. Yu, T. K. Choi, and K.-J. Kong,
J. Phys. G {\bf 46}, 075005 (2019).

\bibitem{phi2017} B.-G. Yu, H. Kim, and K.-J. Kong,
Phys. Rev. D {\bf 95}, 014020 (2017).

\bibitem{baron-regge} V. Barone and E. Predazzi, {\it High-Energy
Particle Diffraction} (Springer, Berlin, 2002); S. Donnachie,
H. G. Dosch, O. Nachtmann, and P. Landshoff, Camb. Monogr. Part.
Phys. Nucl. Phys. Cosmol. {\bf 19}, 1 (2002).

\bibitem{guidal} M. Guidal, J.-M. Laget, and M. Vanderhaeghen,
Nucl. Phys. A {\bf 627}, 645 (1997).

\bibitem{btk2011} B. G. Yu, T. K. Choi, and W. Kim, Phys. Rev. C {\bf 83}, 025208 (2011).

\bibitem{titov1999}  A. I. Titov, T.-S. H. Lee, H. Toki, and O. Streltsova,
Phys. Rev. C {\bf 60}, 035205 (1999).

\bibitem{brownrho} G. E. Brown and M. Rho,
Phys. Rev. Lett. {\bf 66}, 2720 (1991).

\bibitem{hatsudalee} T. Hatsuda and S. H. Lee,
Phys. Rev. C {\bf 46}, R34 (1992).

\bibitem{klinglphi} F. Klingl, T. Waas, and W. Weise,
Phys. Lett. B {\bf 431}, 254 (1998).

\bibitem{glauber} R. J. Glauber, in {\it Lectures in Theoretical
Physics}, edited by W. E. Brittin (Interscience, New York, 1959),
Vol. 1, p. 315.

\bibitem{charles} C. J. Joachain and C. Quigg, Rev. Mod. Phys. {\bf 46}, 279 (1974).

\bibitem{kochelev}  N. I. Kochelev, D.-P. Min, Y. Oh, V. Vento, and A. V. Vinnikov,
Phys. Rev. D {\bf 61}, 094008 (2000).

\bibitem{donn1992} A. Donnachie and P. V. Landshoff, Phys. Lett. B {\bf 296}, 227 (1992).

\bibitem{McClellan1971} G. McClellan, N. Mistry, P. Mostek, H. Ogren,
A. Silverman, J. Swartz, and R. Talman,
Phys. Rev. D {\bf4}, 2683 (1971).

\bibitem{frank2016} L. Frankfurt, V. Guzey, M. Strikman, and M. Zhalov,
Phys. Lett. B {\bf 752}, 51 (2016).

\bibitem{park1972} J. Park {\it et\ al.}, Nucl. Phys. B {\bf 36}, 404 (1972).

\bibitem{aston1982} D. Aston {\it et\ al.}, Nucl. Phys. B {\bf 209}, 56 (1982).

\bibitem{egloff1979} R. M. Egloff {\it et\ al.}, Phys. Rev. Lett. {\bf 43}, 657 (1979).

\bibitem{ballam73} J. Ballam {\it et\ al.}, Phys. Rev. D {\bf 7}, 3150 (1973).

\bibitem{breakstone} A. M. Breakstone {\it et\ al.}, Phys. Rev. Lett. {\bf 47}, 1782 (1981).

\bibitem{derrick} M. Derrick {\it et\ al.}, Z. Phys. C {\bf 73}, 73 (1996).

\bibitem{wu} C. Wu {\it et\ al.}, Eur. Phys. J. A {\bf 23}, 317 (2005).

\bibitem{mibe} T. Mibe {\it et\ al.}, Phys. Rev. Lett. {\bf 95},
182001 (2005).

\bibitem{Renner} B. Renner, Nucl. Phys. B {\bf 30}, 634 (1971).

\bibitem{bulos} F. Bulos {\it et\ al.}, Phys. Rev. Lett. {\bf 22}, 490 (1969).

\bibitem{behrend1970} H.-J. Behrend, F. Lobkowicz, E. H. Thorndike, and A. A. Wehmann,
Phys. Rev. Lett. {\bf 24}, 336 (1970).

\bibitem{dalkarov} O. D. Dalkarov and V. A. Karmanov, Nucl. Phys. A {\bf 445}, 579 (1985).

\bibitem{Strakovsky2020}
I. I. Strakovsky, L. Pentchev, and A. I. Titov, Phys. Rev. C {\bf 101}, 045201 (2020).

\bibitem{gluex-rho2023} S. Adhikari {\it et\ al.} (GlueX Collaboration),
Phys. Rev. C {\bf 108}, 055204 (2023).

\bibitem{gluex-phi2025} F. Afzal {\it et\ al.} (GlueX Collaboration),
Phys. Rev. C {\bf 112}, 025203 (2025).

\bibitem{star1} C. Adler {\it et\ al.} (STAR Collaboration),
Phys. Rev. Lett. {\bf 89}, 272302 (2002).

\bibitem{star2} B. I. Abelev {\it et\ al.} (STAR Collaboration),
Phys. Rev. C {\bf 77}, 034910 (2008).

\bibitem{star3} G. Agakishiev {\it et\ al.} (STAR Collaboration),
Phys. Rev. C {\bf 85}, 014910 (2012).

\bibitem{alice} J. Adam {\it et\ al.} (ALICE Collaboration),
J. High Energy Phys. {\bf 09}, 095 (2015).

\bibitem{eletsky} V. L. Eletsky and B. L. Ioffe,
Phys. Rev. Lett. {\bf 78}, 1010 (1997).

\bibitem{Alvensleben} H. Alvensleben {\it et\ al.},
Phys. Rev. Lett. {\bf 24}, 786 (1970).

\bibitem{bulos1} F. Bulos {\it et\ al.}, SLAC-PUB-541 (1969).

\bibitem{trnka-elsa} D. Trnka {\it et\ al.}, Phys. Rev. Lett. {\bf 94}, 192303 (2005).

\bibitem{brodbeck} T. J. Brodbeck {\it et\ al.},
Nucl. Phys. B {\bf 136}, 95 (1978).

\bibitem{behrend1} H.-J. Behrend {\it et\ al.},
Phys. Rev. Lett. {\bf 27}, 65 (1971).

\bibitem{behrend} H.-J. Behrend {\it et\ al.},
Phys. Rev. Lett. {\bf 24}, 1246 (1970).

\bibitem{braccini1970} P. L. Braccini {\it et\ al.}, Nucl. Phys. B {\bf 24}, 173 (1970).

\bibitem{rodrigues2008} T. E. Rodrigues, ``Omega photoproduction in PrimEx,''
PrimEx Note 56, Jefferson Lab (2008).

\bibitem{mcc2} G. McClellan, N. Mistry, P. Mostek, H. Ogren, A. Osborne,
J. Swartz, R. Talman, and G. Diambrini-Palazzi, Phys. Rev. Lett.
{\bf 26}, 1593 (1971).

\bibitem{pdg2024} S. Navas {\it et\ al.} (Particle Data Group), Phys. Rev. D {\bf 110}, 030001 (2024).

\bibitem{nass} R. Nasseripour {\it et\ al.} (CLAS Collaboration), Phys. Rev. Lett. {\bf 99}, 262302 (2007).

\bibitem{polyanskiy2011} A. Polyanskiy {\it et\ al.},
Phys. Lett. B {\bf 695}, 74 (2011).

\bibitem{hartmann2012} M. Hartmann {\it et\ al.},
Phys. Rev. C {\bf 85}, 035206 (2012).

\bibitem{friman1} B. Friman, Acta Phys. Pol. B {\bf 29}, 3195 (1998).

\bibitem{friman2} B. Friman, M. Lutz, and G. Wolf,
arXiv:nucl-th/0003012.

\bibitem{Ambrosino2009}
F. Ambrosino {\it et\ al.} (KLOE Collaboration),
J. High Energy Phys. {\bf 07}, 105 (2009).

\bibitem{Kimura2018}
D. Kimura, T. Morozumi, and H. Umeeda,
Prog. Theor. Exp. Phys. {\bf 2018}, 123B02 (2018).

\bibitem{kaskulov-mcsimul} M. Kaskulov, E. Hernandez, and E. Oset, Eur. Phys. J. A {\bf 31}, 245 (2007).

\bibitem{muehlich2004} P. M\"{u}hlich, T. Falter, and U. Mosel, Eur. Phys. J. A {\bf 20}, 499 (2004).

\bibitem{muehlich2006} P. M\"{u}hlich and U. Mosel, Nucl. Phys. A {\bf 773}, 156 (2006).

\bibitem{cabrera2004} D. Cabrera, L. Roca, E. Oset, H. Toki, and
M. J. Vicente Vacas, Nucl. Phys. A {\bf 733}, 130 (2004).

\bibitem{Kopeliovich2002} B. Z. Kopeliovich, J. Nemchik, A. Sch\"afer, and A. V. Tarasov,
Phys. Rev. C {\bf 65}, 035201 (2002).

\bibitem{Titov1998} A. I. Titov, Y. Oh, S. N. Yang, and T. Morii, Phys. Rev. C {\bf 58}, 2429 (1998).

\bibitem{riek-buu0} F. Riek {\it et\ al.}, Phys. Lett. B {\bf 677}, 116 (2009).

\bibitem{riek-buu} F. Riek, R. Rapp, Y. Oh, and T.-S. H. Lee, Phys. Rev. C {\bf 82}, 015202 (2010).

\bibitem{das2019} S. Das, Eur. Phys. J. A {\bf 55}, 186 (2019).

\bibitem{Cabrera2017} D. Cabrera, A. N. Hiller Blin, M. J. Vicente Vacas,
and P. Fern\'andez de C\'ordoba, Phys. Rev. C {\bf 96}, 034618 (2017).

\bibitem{das2016} S. Das, Phys. Rev. C {\bf 94}, 025204 (2016).

\bibitem{btk2024} T. K. Choi, K.-J. Kong, and B.-G. Yu, Phys. Rev. C {\bf 111}, 064608 (2025); arXiv:2409.05129.

\bibitem{btk2025} K.-J. Kong, T. K. Choi, and B.-G. Yu, Chin. Phys. C {\bf 50}, 084106 (2026); arXiv:2506.15331.

\bibitem{btk2026} T. K. Choi, K.-J. Kong, and B.-G. Yu, arXiv:2607.00566.

\end{thebibliography}
\end{document}